\IfFileExists{revtex4-1.cls}
 {\documentclass[floats,floatfix,amssymb,prd,twocolumn,superscriptaddress,nofootinbib,preprintnumbers]{revtex4-1}\bibliographystyle{apsrev4-1}}
 {\documentclass[floats,floatfix,amssymb,prd,twocolumn,superscriptaddress,nofootinbib,preprintnumbers]{revtex4-2}\bibliographystyle{apsrev4-2}}
\makeatletter
\let\NAT@sort\z@
\makeatother
\usepackage{float}
\IfFileExists{placeins.sty}{\usepackage[section]{placeins}}{}
\usepackage{subcaption}
\usepackage{ragged2e}

\DeclareCaptionJustification{justified}{\justifying}
\usepackage{amssymb,amsmath,verbatim,mathtools,etoolbox,graphicx,microtype,afterpage,bm}
\usepackage[dvipsnames, usenames]{xcolor}
\definecolor{linkcolor}{rgb}{0.0,0.3,0.5}
\definecolor{bluscuro}{rgb}{0.15, 0.2, .85}
\usepackage{booktabs}
\usepackage[unicode, colorlinks=true, linkcolor=black, citecolor=bluscuro, filecolor=linkcolor, urlcolor=bluscuro, pdfusetitle]{hyperref}
\IfFileExists{cleveref.sty}{\usepackage{cleveref}}{}
\usepackage[T1]{fontenc}
\usepackage[utf8]{inputenc}
\usepackage{tabularx}
\usepackage{mathtools}
\IfFileExists{multirow.sty}{\usepackage{multirow}}{}
\usepackage{lmodern}
\newif\ifhaveorcidlink
\IfFileExists{orcidlink.sty}{\haveorcidlinktrue}{\haveorcidlinkfalse}
\ifhaveorcidlink\usepackage{orcidlink}\else
\usepackage{tikz}
\DeclareRobustCommand{\orcidlink}[1]{\texorpdfstring{\href{https://orcid.org/#1}{\raisebox{-0.15ex}{\tikz{\node[circle,fill={rgb,255:red,166;green,206;blue,57},inner sep=0.5pt,text=white,font=\sffamily\bfseries\tiny]{iD};}}}}{}}
\fi
\allowdisplaybreaks

\newcommand{\tsig}{t_{\rm sigmoid}}
\newcommand{\wsig}{\sigma_{\rm sigmoid}}

\newcommand{\sapienza}{Dipartimento di Fisica, Sapienza Universit\`a di Roma, Piazzale Aldo Moro 5, 00185, Roma, Italy}
\newcommand{\infn}{INFN, Sezione di Roma, Piazzale Aldo Moro 2, 00185, Roma, Italy}

\begin{document}

\title{Augmenting Effective-One-Body  Waveforms with Quadratic Quasinormal Modes}

\author{Francesco Crescimbeni\,\orcidlink{0009-0001-4088-5443}}
\email{francesco.crescimbeni@uniroma1.it}
\affiliation{\sapienza}
\affiliation{\infn}

\author{Gregorio Carullo\,\orcidlink{0000-0001-9090-1862}}
\email{gregorio.carullo@ligo.org}
\affiliation{School of Physics and Astronomy \& Institute for Gravitational Wave Astronomy, University of Birmingham,
Birmingham, B15 2TT, United Kingdom}

\begin{abstract}
We extend the post-merger portion of the effective-one-body model \texttt{TEOBResumS}, describing black hole binary mergers signals, to include the dominant quasinormal mode quadratic coupling predicted by second-order black-hole perturbation theory.
We incorporate the stationary $(2,2,0)\times(2,2,0)$ contribution into the late-time portion of the $(\ell,|m|)=(4,4)$ harmonic, where the non-linear term is fixed by the parent linear $(2,2,0)$ mode via the complex amplitude ratio predicted by perturbation theory.
Lacking an analytical model for the early post-merger regime, we describe its dynamical-to-stationary transition through an activation function and calibrate the resulting waveform to nonprecessing, quasi-circular numerical-relativity simulations across the binary parameter space.
The resulting model substantially improves agreement with numerical relativity, reducing the mean of the mismatches by more than an order of magnitude.
Our results show that incorporating black hole perturbation theory predictions can significantly improve models of comparable-mass mergers employed in astrophysical inference, an important step to match the requirements of high-signal-to-noise observations with current and next-generation gravitational-wave detectors.
\end{abstract}

\maketitle

\section{Introduction}

The ringdown stage of astrophysical binary black hole (BH) coalescences provides a direct probe of the strong-field dynamics of the merger remnant (see~\cite{Berti:2025hly} for an extensive review on the topic).
Away from the merger, when the remnant can be described as a stationary perturbation of a Kerr BH, the gravitational-wave (GW) signal can be mainly decomposed into a superposition of damped oscillations with fixed amplitudes, or quasinormal modes (QNMs)~\cite{Regge:1957td,Vishveshwara:1970zz,Zerilli:1970se,Press:1971wr,Teukolsky:1972my,Teukolsky:1973ha,Leaver:1986gd}.
In General Relativity (GR), their complex frequencies are uniquely determined by the mass and angular momentum of the remnant.
Given the generality of such process beyond a Kerr BH in GR, measuring these resonances provides not only a way of improving astrophysical properties measurements, but also to test the Kerr hypothesis and search for new physics, a research program known as Black Hole Spectroscopy~\cite{Detweiler:1980gk,Dreyer:2003bv,Berti:2005ys,Berti:2007zu,Meidam:2014jpa}.

The accuracy of these techniques relies on the waveform model used to describe the post-merger signal.
A linear QNM expansion with constant excitation amplitudes becomes increasingly accurate as the remnant approaches its asymptotic stationary linear state, whereas closer to the merger the signal contains nonlinearities and dynamical effects, which in principle are hard to model.
This gives rise to a compromise in ringdown analyses, whereas starting sufficiently late improves the validity of the perturbative description, hence the physical interpretability of the measurement, the price to pay is an exponentially decreasing signal-to-noise ratio (SNR).
This problem will become increasingly important for future high-SNR observations, for which small waveform inaccuracies can become a dominant source of systematic error~\cite{Purrer:2019jcp,Kapil:2024zdn,Dhani:2024jja,Gupta:2024gun,Capuano:2025kkl,Crescimbeni:2025ytx,Marsat:2026lisa}.

To circumnavigate this problem, a complementary description for the merger and post-merger dynamics is employed in the effective-one-body (EOB) framework~\cite{Buonanno:1999cu,Buonanno:2000ef,Damour:2001tt}, which combines analytical information on the two-body dynamics with input from numerical relativity (NR). The description of the coalescence is phenomenologically extended through the merger into the post-merger regime by suitable numerical ansatzes.
Two main families of EOB waveform models have been developed: \texttt{SEOBNR}~\cite{Taracchini:2012ig,Taracchini:2013rva,Bohe:2016gbl,Cotesta:2018fcv,Ossokine:2020kjp,Pompili:2023tna,Ramos-Buades:2023ehm} and \texttt{TEOBResumS}~\cite{Nagar:2018zoe,Nagar:2020pcj,Akcay:2020qrj,Nagar:2020xsk,Gamba:2021ydi,Nagar:2023zxh}.
Although differing in their analytical construction, resummation choices, and calibration strategy, both approaches use NR simulations to model the nonlinear regime during the merger and early post-merger, where a standard perturbative description is not readily applicable (see, however, recent progress in e.g. Refs.~\cite{Kuchler:2025hwx,DeAmicis:2025xuh,DeAmicis:2026tus,Ma:2026qbq,DeAmicis:2026wqd,Ma:2026hcb,Nakamoto:2026rah,Arnaudo:2026tcy,Kuntz:2026crc,Bourg:2026clj}).
A similar model structure underlies time-domain versions of the \texttt{Phenom} waveform family~\cite{Estelles:2020osj,Estelles:2020twz,Estelles:2021gvs}.
On the other hand, frequency-domain models in this family describe the waveform amplitude and phase directly in the Fourier domain, adopting alternative phenomenological descriptions of the merger and ringdown calibrated to NR simulations~\cite{Husa:2015iqa,Khan:2015jqa,Pratten:2020fqn,Garcia-Quiros:2020qpx,Pratten:2020ceb}. Finally, recent efforts in modelling the full post-merger with BH greybody factors in the frequency domain has been developed~\cite{Oshita:2023cjz, Rosato:2025ulx, Rosato:2026apq, Rosato:2026tsr}.

Within the \texttt{TEOBResumS} framework, the post-merger signal is described by the \texttt{TEOBPM} model~\cite{Nagar:2020pcj,Damour:2014yha,DelPozzo:2017rka,Nagar:2019wds,Gennari:2023gmx}, where for each multipole, the dominant QNM decay is factored out, and the residual time-dependent amplitude and phase evolution is modeled with phenomenological functions calibrated to NR simulations.
Previous comparisons with NR have shown that this prescription is particularly accurate for the dominant $(2,2)$ harmonic, while larger modeling uncertainties remain for higher-order multipoles~\cite{Gennari:2023gmx, Crescimbeni:2025ytx}.

In this work, we include one physical effect responsible for this lack of accuracy, which is the second-order quasinormal mode coupling.
Unlike other perturbative effects that have been previously included in certain models (e.g. mode-mixing~\cite{Pompili:2023tna}), this is the first time beyond-linear couplings have been incorporated in semi-analytical templates modeling the entire post-merger emission.
These contributions have been identified in NR simulations only in recent years~\cite{Cheung:2022rbm,Mitman:2022qdl}, and in parallel there has been an advancement in higher-order black-hole perturbation
theory~\cite{Lagos:2022otp,Redondo-Yuste:2023seq,Bucciotti:2023ets,Zhu:2024rej,Ma:2024qcv}, progressing from the first studies of second-order quasinormal modes~\cite{Ioka:2007ak,Nakano:2007cj} to achieve accurate Kerr amplitude calculations~\cite{Bourg:2024jme,Khera:2024bjs}, see Chapter 4 of~\cite{Berti:2025hly} for a review.
In addition, cubic QNMs have also been identified in NR waveforms~\cite{Dyer:2025hdt}, and their coupling coefficients have been computed for Kerr and Schwarzschild BHs using third-order perturbation theory~\cite{Khera:2026lna,Chen:2026wlo}.

The effect under consideration here stems from the following: at second order in BH perturbation theory, pairs of linear QNMs couple, entering as a source term of the Teukolsky equation and giving rise to quadratic quasinormal modes (QQNMs), whose complex frequencies are determined by those of their parent modes~\cite{Gleiser:1996yc,Lagos:2022otp,Bucciotti:2023ets,Ma:2024qcv,Bucciotti:2024zyp}.
A prominent example is the self-coupling of the fundamental $(2,2,0)$ mode, which generates a quadratic contribution to the $(4,4)$ harmonic with complex frequency
$\sigma_{220\times220}=2\sigma_{220}$, where $\sigma_{\ell mn}$ is the complex frequency of the linear $(\ell,m,n)$ QNM. Numerical simulations show that the amplitude of this contribution scales quadratically with that of the parent $(2,2,0)$ mode and can be comparable to, or even larger than, the corresponding linear $(4,4,0)$ mode~\cite{Cheung:2022rbm, Mitman:2022qdl, Redondo-Yuste:2023seq, Qiu:2023lwo, Zhu:2024rej}. This makes the $(4,4)$ harmonic a natural testing ground for incorporating second-order information explicitly into post-merger waveform models employed to measure astrophysical BH parameters in inspiral-merger-ringdown waveforms.

In this work, we extend the \texttt{TEOBPM} waveform model of the $(4,4)$ harmonic by explicitly including the quadratic $(2,2,0)\times(2,2,0)$ contribution.
Rather than (arbitrarily) assuming that the quadratic mode is fully developed at the waveform peak, we introduce a smooth activation that suppresses its contribution during the earliest post-merger stage where we lack analytical control, and saturates during the stationary regime to the quadratic QNM predicted by perturbation theory.
We calibrate the resulting model to NR simulations of quasi-circular binaries with intrinsic angular momenta (spins) aligned to the orbital angular momentum, across the spin and mass ratio parameter space.
The inclusion of the quadratic contribution substantially improves the agreement with NR, reducing the mean of the $(4,4)$ mismatch of the previous \texttt{TEOBPM} model from $5.6\times10^{-3}$ to $3.5\times10^{-4}$ over all the simulations.
Incorporating explicit second-order structure can thus significantly improve the modeling of higher-order post-merger harmonics and represents an important advancement to be integrated into standard semi-analytical waveform models in light of high SNR observations.

The paper is structured as follows. In Sec.~\ref{sec:postmerger-model},
we describe the \texttt{TEOBPM} baseline and its extension to include the quadratic mode.
In Sec.~\ref{sec:methods}, we describe the NR simulations, the calibration procedure, and the time-domain mismatch
used to assess the model accuracy.
In Sec.~\ref{sec:results}, we present the calibration results, compare our model with other state-of-the-art waveform models, and discuss its observational implications. Finally, in Sec.~\ref{sec:conclusions}, we summarize our results and discuss possible future directions.

\section{Post-merger waveform model}
\label{sec:postmerger-model}
If not otherwise specified, we use natural units with $c = G = 1$. We always consider quasi-circular, aligned-spin binaries, with masses $(m_1,m_2)$, total mass $M=m_1+m_2$ and dimensionless spins $\vec\chi_i=(0,0,\chi_i)$, for i=1,2. We define the mass ratio as $q\equiv m_1/m_2\geq1$ and the symmetric mass ratio as $\nu=\frac{m_1m_2}{M^2}$. We further define
\begin{equation}
\begin{cases}
\delta=\sqrt{1-4\nu},\\ 
\chi_{\pm}=\frac{m_1^2\chi_1 \pm m_2^2\chi_2}{M^2},
\end{cases}
\label{eq:parameter_space_combinations}
\end{equation}
representing parameter combinations used for the fits across the binary parameter space.
Finally, $M_f$ and $\chi_f$ denote the mass and the dimensionless spin of the remnant.

\subsection{\texttt{TEOBPM} baseline}
\label{sec:eob-postmerger}

We model the post-merger signal using the time-domain ansatz of Ref.~\cite{Damour:2014yha} (see also~\cite{Baker:2008mj} for an earlier example), implemented in the multipolar \texttt{TEOBResumS} model for non-spinning binaries~\cite{Nagar:2019wds} and later extended to spin-aligned systems~\cite{Nagar:2020pcj}.
For each spherical-harmonic multipole, we introduce the dimensionless time
\begin{equation}
\tau_{\ell m}=\frac{t-t_{\ell m}^{\mathrm{peak}}}{M_f}
\label{tau_lm}
\end{equation}
and the complex $(\ell,m,n)$ QNM frequency
\begin{equation}
    \sigma_{\ell m n}
    =
    \alpha_{\ell mn}+i\omega_{\ell mn}.
\end{equation}
The \texttt{TEOBPM} post-merger multipole, normalized by the symmetric mass ratio $\nu$, is written
as~\cite{Damour:2014yha}
\begin{equation}
    h_{\ell m}^{\texttt{TEOBPM}}(\tau_{\ell m})
    =
   \nu\,
    e^{-\sigma_{\ell m0}\tau_{\ell m}-i\phi_{\ell m}^{\mathrm{mrg}}}
    \bar{h}_{\ell m}(\tau_{\ell m}),
    \label{eq:eob-postmerger-ansatz_1}
\end{equation}
where we define the residual waveform
\begin{equation}
    \bar{h}_{\ell m}
    =
    A_{\bar{h}}(\tau_{\ell m})\,e^{i\phi_{\bar{h}}(\tau_{\ell m})},
    \label{eq:eob-postmerger-ansatz_2}
\end{equation}
with residual amplitude and phase given by, respectively,
\begin{equation}
    A_{\bar{h}}(\tau_{\ell m})
    =
    c_{1,\ell m}^A
    \tanh\!\left(c_{2,\ell m}^A\tau_{\ell m}+c_{3,\ell m}^A\right)
    +
    c_{4,\ell m}^A
    \label{eq:eob_A}
\end{equation}
and
\begin{multline}
    \phi_{\bar{h}}(\tau_{\ell m}) = -c_{1,\ell m}^\phi \\*
    \times \log\!\left[
        \frac{
            1
            +c_{3,\ell m}^\phi e^{-c_{2,\ell m}^\phi\tau_{\ell m}}
            +c_{4,\ell m}^\phi e^{-2c_{2,\ell m}^\phi\tau_{\ell m}}
        }{
            1+c_{3,\ell m}^\phi+c_{4,\ell m}^\phi
        }
    \right].
    \label{eq:eob_phi}
\end{multline}

In the standard \texttt{TEOBPM} model, five constraints are imposed, so that the ansatz has the correct behavior at $\tau_{\ell m}=0$ and at late times~\cite{Nagar:2019wds}.
For the amplitude parameters, we have
\begin{align}
    c_{1,\ell m}^A
    &=
    A_{\ell m}^{\mathrm{peak}}\,\alpha_{\ell m0}\,
    \frac{\cosh^2\!\left(c_{3,\ell m}^A\right)}{c_{2,\ell m}^A},
    \nonumber\\
    c_{2,\ell m}^A
    &=
    \frac{\alpha_{21}^{\ell m}}{2},
    \nonumber\\
    c_{4,\ell m}^A
    &=
    A_{\ell m}^{\mathrm{peak}}
    -
    c_{1,\ell m}^A\tanh\!\left(c_{3,\ell m}^A\right),
    \label{eq:eob-amplitude-constraints}
\end{align}
while for the phase ones
\begin{align}
    c_{1,\ell m}^\phi
    &=
    \Delta\omega_{\ell m}\,
    \frac{1+c_{3,\ell m}^\phi+c_{4,\ell m}^\phi}
         {c_{2,\ell m}^\phi\left(c_{3,\ell m}^\phi+2c_{4,\ell m}^\phi\right)},
    \nonumber\\
    c_{2,\ell m}^\phi
    &=
    \alpha_{21}^{\ell m},
    \label{eq:eob-phase-constraints}
\end{align}
where $\alpha_{21}^{\ell m}=\alpha_{\ell m1}-\alpha_{\ell m0}$, with $\alpha_{\ell m1}$ the inverse damping time of the first overtone, and $\Delta\omega_{\ell m}=\omega_{\ell m0}-M_f\omega_{\ell m}^{\mathrm{peak}}$.
The conditions on $c_{2,\ell m}^A$ and $c_{2,\ell m}^\phi$ fix the late-time decay of the residual amplitude and phase. The other three are imposed at the peak, $\tau_{\ell m}=0$: $c_{4,\ell m}^A$ fixes the amplitude, $c_{1,\ell m}^A$ makes the peak a maximum of the amplitude, and $c_{1,\ell m}^\phi$ fixes the frequency.
Throughout, peak quantities are computed via closed-form fits from the baseline model~\cite{Nagar:2020pcj}.

\subsection{Sigmoid-activated quadratic mode}
\label{sec:sigmoid-quadratic-mode}

To include the leading nonlinear contribution to the $(\ell,|m|)=(4,4)$ harmonic, we augment the \texttt{TEOBPM} baseline of Sec \ref{sec:eob-postmerger} with
the quadratic $(2,2,0)\times(2,2,0)$ mode. We write the complete waveform,
divided by the symmetric mass ratio, as
\begin{equation}
    \frac{h_{44}(t)}{\nu}
    =
    \frac{h_{44}^{\texttt{TEOBPM}}(t)}{\nu}
    +
    Q_{220\times220}(t),
    \label{eq:h44-full-model}
\end{equation}
where $h_{44}^{\texttt{TEOBPM}}$ is given by Eq. \eqref{eq:eob-postmerger-ansatz_1}, and
\begin{equation}
    Q_{220\times220}(t)
    =
    \mathcal{S}(\tau_{44})\,
    e^{i\left[\phi_S\left(1-\mathcal{S}(\tau_{44})\right)\right]}\,
     \, A_q \, e^{i\phi_q} \, e^{-\sigma_{220\times220}\tau_{22}},
    \label{eq:h44-quadratic-mode}
\end{equation}
where:
\begin{equation}
    \mathcal{S}(\tau_{44})
    =
    \frac{1}{2}
    \left[
        1+
        \tanh\left(
            \frac{
                \tau_{44}-\tsig
            }{
                \wsig
            }
        \right)
    \right]
    \label{eq:quadratic-sigmoid}
\end{equation}
is a sigmoid function that describes the activation of the quadratic mode over time. Here, $\tsig$ determines the midpoint of the activation, and it is measured from the $(4,4)$ peak, while $\wsig>0$ controls its duration. At late times, $\mathcal{S}\rightarrow1$, and Eq.~\eqref{eq:h44-quadratic-mode} approaches a damped quadratic QNM with amplitude $A_q$ and phase $\phi_q$ with the complex frequency fixed by its parent mode
\begin{equation}
    \sigma_{220\times220}
    =
    2\sigma_{220},
    \label{eq:quadratic-frequency}
\end{equation}
where $\sigma_{220}$ is computed with the \texttt{qnm} package~\cite{Stein:2019mop}.
This term is referenced to the peak of the (2,2) mode, as it is fixed by the linear (2,2,0) component.

\subsubsection{Peak constraints}
\label{sec:peak-constraints}

In the standard \texttt{TEOBPM} model, the amplitude at $\tau_{44}=0$ is fixed to $A_{44}^{\rm peak}$. Once the quadratic mode is included, this constraint must instead be imposed on the complete
waveform. We therefore require
\begin{equation}
    \frac{\left|h_{44}(\tau_{44}=0)\right|}{\nu}
    =
    A_{44}^{\rm peak}.
    \label{eq:peak-amplitude-condition}
\end{equation}
Let $A_0\equiv A_{\bar h}(0)$ denote the amplitude of the
linear contribution at $\tau_{44}=0$. Since
$\phi_{\bar h}(0)=0$ by construction, Eq.~\eqref{eq:eob-postmerger-ansatz_2} gives
$\bar h_{44}(0)=A_0$. Substituting this into Eq.~~\eqref{eq:eob-postmerger-ansatz_1},
we obtain
\begin{equation}
    \frac{h_{44}^{\texttt{TEOBPM}}(\tau_{44}=0)}{\nu}
    = A_0 e^{-i\phi_{\rm mrg}},
\end{equation}
where $\phi_{\rm mrg}\equiv\phi_{44}^{\rm mrg}$.
Factoring out this phase from the complete waveform and
defining
\begin{equation}
    q_0 \equiv
    Q_{220\times220}(\tau_{44}=0)
    e^{i\phi_{\rm mrg}},
\end{equation}
we can rewrite the peak-amplitude constraint as
\begin{equation}
    |A_0+q_0|^2
    =
    \left(A_{44}^{\rm peak}\right)^2.
\end{equation}
Solving for the real amplitude $A_0$ yields
\begin{equation}
    A_0 =
    -\mathrm{Re}(q_0)
    +
    \sqrt{
        \left(A_{44}^{\rm peak}\right)^2
        -
        \left[\mathrm{Im}(q_0)\right]^2
    }
    \label{eq:linear-peak-amplitude}
\end{equation}
where the positive sign in front of the square root is chosen to ensure that $A_0 \to A_{44}^{\rm peak}$ in the limit $q_0 \to 0$.

The frequency condition on $c_{1,44}^\phi$ of Eq.~\eqref{eq:eob-phase-constraints} is instead unchanged compared to the baseline \texttt{TEOBPM} model, so that the frequency of $h_{44}^{\texttt{TEOBPM}} (\tau_{44}=0)$ is $M_f\omega_{44}^{\rm peak}$, with $\omega_{44}^{\rm peak}$ given by the quasi-circular fits of \texttt{TEOBPM}.
The latter was found to be sufficiently accurate for our purposes, and attempting to release this constraint led to a higher degree of degeneracy in the coefficients determining the activation of the quadratic modes.
We chose to avoid this degeneracy in order to preserve the physical late-time quadratic content, as described in more detail below.

\subsubsection{Late time conditions}
\label{sec:late-time-conditions}
We also impose late-time conditions after the merger, where the QNM regime is valid. First, we fix both the late-time amplitude $A_q$ and phase $\phi_q$ of the quadratic mode with the predictions of second-order perturbation theory.
To do so, we first consider the late-time behaviour of the $(2,2)$ harmonic of \texttt{TEOBPM}, which can be extracted from Eqs.~\eqref{eq:eob-postmerger-ansatz_1}--\eqref{eq:eob_phi} at $\tau_{22}\gg1$:

\begin{subequations}\label{eq:teobpm}
\begin{align}
&h^{\rm \texttt{TEOBPM}}_{22} (\tau_{22}) \underset{\tau_{22} \gg 1}{\coloneqq} h^{\rm \texttt{TEOBPM}, QNM}_{22} (\tau_{22})\\
&\approx \nu\tilde{A}_{220}  \, e^{-\sigma_{220}\tau_{22}} = \nu A_{220} \cdot e^{i\phi_{220}}\,e^{-\sigma_{220}\tau_{22}}  \, ,
\end{align}
\end{subequations}
with complex amplitude
\begin{subequations}\label{eq:A220}
\begin{align}
    \tilde{A}_{220}
    &=
    \left(c_{1,22}^A+c_{4,22}^A\right)
    e^{i\left[c_{1,22}^\phi\log\left(1+c_{3,22}^\phi+c_{4,22}^\phi\right)-\phi_{22}^{\rm mrg}\right]},
    \label{eq:A220_complex}\\
    A_{220}
    &= \left(c_{1,22}^A+c_{4,22}^A\right),
    \label{eq:A220_modulus}\\
    \phi_{220}
    &= \left[c_{1,22}^\phi\log\left(1+c_{3,22}^\phi+c_{4,22}^\phi\right)-\phi_{22}^{\rm mrg}\right].
    \label{eq:A220_arg}
\end{align}
\end{subequations}
where $A_{220}$ and $\phi_{220}$ are the amplitude and phase of the fundamental $(2,2,0)$ mode, and $\phi_{22}^{\rm mrg}$ is the phase $\phi_{\ell m}^{\rm mrg}$ of Eq.~\eqref{eq:eob-postmerger-ansatz_1} for $(\ell,m)=(2,2)$.
We obtain the latter by fitting the standard \texttt{TEOBPM} $(2,2)$ mode to the NR $(2,2)$ harmonic of the same simulation from its peak with $\phi_{22}^{\rm mrg}$ as the only free parameter, and taking the circular mean of its posterior.
At second order, the quadratic mode is proportional to the square of its parent \cite{Cheung:2022rbm,Mitman:2022qdl}:
\begin{equation}
h_{44}^{220\times220}=R(\chi_f)\cdot \bigl(h^{\rm \texttt{TEOBPM}, QNM}_{22}\bigr)^2
\end{equation}
where the coefficients are taken from the frequency-domain calculation of Ref.~\cite{Khera:2024bjs},
\begin{align}
    R(\chi_f)
    &=
    R_{++}(\chi_f)+R_{+-}(\chi_f),
    \label{eq:R-perturbation-theory}\\
    R_{+\pm}(\chi_f)
    &=
    \Bigl(\sum_{i=0}^{7}A_i^{\pm}\chi_f^{\,i}\Bigr)
    \exp\Bigl(i\sum_{i=0}^{7}\phi_i^{\pm}\chi_f^{\,i}\Bigr),
    \nonumber
\end{align}
where $\pm$ denote the prograde and retrograde modes, respectively, and with the coefficients $A_i^{\pm}$ and $\phi_i^{\pm}$ given in Tabs.~II and~III of Ref.~\cite{Khera:2024bjs}.
For a nonprecessing binary, in which reflection symmetry relates the amplitude of each mode to that of its mirror mode, $R_{++}$ and $R_{+-}$ describe the two channels through which the quadratic mode is sourced, namely the coupling of the $(2,2,0)$ mode with itself and with its mirror mode.
By squaring $h_{22}$, and recalling that Eq.~\eqref{eq:h44-full-model} is written for $h_{44}/\nu$, the quadratic contribution of Eq.~\eqref{eq:h44-quadratic-mode} must reach at late times the amplitude
\begin{equation}
    A_q
    =
    \nu\,|R(\chi_f)|\left(A_{220}\right)^2
    =
    |R(\chi_f)|\,
    \nu\,
    \left(
        c_{1,22}^A+c_{4,22}^A
    \right)^2.
    \label{eq:quadratic-amplitude}
\end{equation}
Note that, to align with standard \texttt{TEOBPM} $A_{220}$ and $A_q$ have been defined as the amplitudes of $h_{22}/\nu$ and $h_{44}/\nu$, hence the physical amplitudes of the $(2,2,0)$ and quadratic modes are $\nu A_{220}$ and $\nu A_q=|R(\chi_f)|\left(\nu A_{220}\right)^2$.
Similarly, the late-time phase of the quadratic mode can be written as
\begin{equation}
    \phi_q
    =
    \arg(R(\chi_f))+2 \phi_{220}.
    \label{eq:quadratic-late-phase}
\end{equation}
Here and throughout this work, the multipoles and all the phases, including $\phi_{\rm mrg}$, $\phi_{220}$, $\phi_q$, $\phi_S$ and $\Delta\phi$ of Sec.~\ref{sec:asymptote}, follow the sign convention of the SXS waveforms, namely $h_+-i\,h_\times=\sum_{\ell m}h_{\ell m}\,{}_{-2}Y_{\ell m}$, so that at late times $h_{\ell m}\propto e^{-\sigma_{\ell mn}\tau_{\ell m}}$, and the phase of the $m>0$ multipoles decreases in time, as in Eq.~\eqref{eq:eob-postmerger-ansatz_1}.

The fits of Ref.~\cite{Khera:2024bjs} cover $0\leq\chi_f\leq0.95$, which contains the positive remnant spins of all our simulations ($\chi_f\leq0.92$). For the remnants with $\chi_f<0$, all with $\chi_f\geq-0.35$, the spin of the final BH is anti-aligned with the orbital angular momentum and the parent mode is the counter-rotating $(2,2,0)$ mode. The method of Ref.~\cite{Khera:2024bjs} applies to this case, but its fits do not cover it. We therefore evaluate Eq.~\eqref{eq:R-perturbation-theory} at $|\chi_f|$, which is exact at $\chi_f=0$, but approximate otherwise. We check this approximation against the numerical-relativity scattering experiments of Ref.~\cite{Zhu:2024rej}, which measure the quadratic coupling of both the co-rotating and the counter-rotating $(2,2,0)$ modes as a function of spin.\footnote{We digitised the results of~\cite{Zhu:2024rej} off its Fig.~4, lacking closed-form expressions. Its counter-rotating coupling is defined for the $m=2$ multipole around a BH with positive spin, and we complex-conjugate it to map it onto the $(2,2)$ multipole in a frame aligned with the orbital angular momentum.}
Their co-rotating coupling agrees with Eq.~\eqref{eq:R-perturbation-theory} within $1.1\sigma$ in both amplitude and phase for $0\leq\chi\leq0.9$, providing a check of accuracy in the common validity regime, and their counter-rotating coupling at $\chi=0$, $0.2$ and $0.4$ agrees with Eq.~\eqref{eq:R-perturbation-theory} evaluated at $|\chi_f|$ within $1.1\sigma$ in amplitude and $1.3\sigma$ in phase, fully within the original analysis uncertainties.
This validates our approximation for remnants with $\chi_f<0$.

In addition, we constrain the linear $(4,4,0)$ contribution using its late-time amplitude measured directly on NR. Since
$\tanh(c_{2,44}^A\tau_{44}+c_{3,44}^A)\approx1$ at late times, the asymptotic reduced \texttt{TEOBPM} amplitude satisfies
\begin{equation}
    c_{1,44}^A+c_{4,44}^A
    =
    a_{l}(\delta,\chi_+,\chi_-),
    \label{eq:late-time-asymptote-constraint}
\end{equation}
where $a_{l}$ is obtained from late-time fits to the NR $(4,4)$ mode and globally fitted across the binary parameter space, as described in Sec.~\ref{sec:asymptote}. Combining the peak-amplitude constraint of Eq.~\eqref{eq:linear-peak-amplitude} with the late-time constraint of Eq.~\eqref{eq:late-time-asymptote-constraint}
yields
\begin{equation}
    c_{1,44}^A =
    \frac{a_{l}-A_0}{1-\tanh(c_{3,44}^A)},
    \qquad
    c_{4,44}^A = a_{l}-c_{1,44}^A.
    \label{eq:c1A-c4A-modelE}
\end{equation}

Together with the peak condition of Sec.~\ref{sec:peak-constraints}, this constraint fixes $c_{1,44}^A$ and $c_{4,44}^A$, without imposing the amplitude peak at $\tau_{44}=0$.

Moreover, notice that, as we will discuss throughout the text, adding the quadratic mode to the \texttt{TEOBPM} template introduces parameters that can be degenerate with those of the linear ansatz, hence we keep the latter as constrained as possible.

For the amplitude parameters, we set $c_{3,44}^A=0$, which would otherwise be degenerate with the activation of the quadratic mode $\tsig$. For the phase instead, we keep both conditions of Eq.~\eqref{eq:eob-phase-constraints} and set $c_{4,44}^\phi=0$, so that $c_{3,44}^\phi$ is the only free phase coefficient. Indeed, we found that letting the fixed parameter be a free one would introduce degeneracies that are hard to disentangle, and would overall worsen the construction of the global fits. Both choices are motivated by the fits on NR simulations in Sec.~\ref{sec:early-time-parameters}.

With these caveats, the remaining quantities that are calibrated against NR simulations are only $c_{3,44}^\phi$, $\tsig$, $\wsig$ and $\phi_S$.

\section{Methods}
\label{sec:methods}
In this section, we describe the methodology adopted
to calibrate the waveform model introduced in Sec. \ref{sec:postmerger-model}
against NR simulations. After describing the NR simulations in Sec.~\ref{sec:simulations}, in Sec.~\ref{sec:local-fits} we introduce the fitting procedure of the given model against NR simulations,  while Sec. \ref{sec:global-fits} describes how to obtain closed-form estimations of the parameters as a function of the parameter space. Finally, in Sec. \ref{sec:td_mismatch}, we describe the time-domain mismatch formalism that is used to assess the accuracy of the given model against NR simulations.

\subsection{Numerical-relativity simulations}
\label{sec:simulations}
We compare our model against the SXS catalog of NR simulations~\cite{Boyle:2019kee, Scheel:2025jct}.
Each of the simulations we considered is labeled \texttt{SXS:BBH:NNNN}, with \texttt{NNNN} denoting a unique simulation ID corresponding to a set of progenitor parameters.
We restrict our analysis to non-precessing quasi-circular binaries with spin components in the $x$ and $y$ directions, such that $|\chi_{i,x}|, |\chi_{i,y}| \lesssim 10^{-3}$, and with eccentricity $e_0\lesssim10^{-3}$. Thus, in our case, the progenitor parameters are identified by
\begin{equation}
\theta=(\nu,\chi_{1},\chi_{2})
\end{equation}
where the spins are aligned with the orbital angular momentum axis.
We select ID>999, which still leads to a total of 375 simulations, while avoiding low-resolution data.
The simulations are then divided in three regions of the parameter space, and each set is composed of a calibration and a validation set: i) \emph{equal-mass, equal-spin} ($|q-1|<10^{-3}$, $|\chi_1-\chi_2|<10^{-3}$), with $\chi_1=\chi_2\approx\chi$; ii) \emph{non-spinning} ($|\chi_1|,|\chi_2|<10^{-3}$, $1<q\leq20$); iii) \emph{generic aligned masses and spins}, where $1\leq q\leq15$, including equal-mass binaries with unequal spins, $-0.90\leq\chi_{1}\leq0.90$ and $-0.90\leq\chi_{2}\leq0.95$. 
The same binary is often simulated more than once in the SXS catalog, especially along the two one-dimensional sequences. Simulations of the same configuration, identified by the values of $q$, $\chi_1$ and $\chi_2$ rounded to one decimal, are therefore always assigned to the same set, so that a binary never appears in both the calibration and the validation set. To cover the parameter space evenly, we bin the simulations in $q$ and $\chi_{\rm eff}$ (5 and 3 bins, respectively) and, in each bin, we draw configurations at random and assign them to the validation set until it contains about 40\% of the simulations of the bin. The procedure is applied separately to the two one-dimensional sequences and to the simulations with generic spins, which enter different steps of the global fits (see Sec.~\ref{sec:global-fits}). This leaves 25 equal-mass, equal-spin, 25 non-spinning and 180 generic-spin simulations for calibration, while the remaining 11, 13 and 121 are used for validation.

\subsection{Local fits}
\label{sec:local-fits}
For each set of progenitor parameters $\theta$, to access the $(\ell,|m|)$ harmonics of each NR waveform $h^{\rm NR}_{\ell m} (t,\theta)$, we make use of the \texttt{sxs} package~\cite{SXSPackage_v2025.0.15}.
The latter is interfaced through \texttt{bayRing}~\cite{carullo_gregorio_2023_8284026, Redondo-Yuste:2023seq}, a publicly available \texttt{python} package that relies on \texttt{pyRing}~\cite{pyRing, Carullo:2019flw} to access ringdown waveform models, and on the \texttt{qnm}~\cite{Stein:2019mop} package to compute QNM frequencies.

Within \texttt{bayRing}, the NR waveform and the model are aligned in time with the origin at the peak of the $(2,2)$ mode $t_{\rm peak}^{(2,2)}$.
Then, the free parameters of the model are sampled with \texttt{cpnest}~\cite{cpnest}, with the white heteroscedastic Gaussian likelihood
\begin{equation}
    \log\mathcal{L}(h^{\rm NR}\,|\,\boldsymbol{\lambda})
    =
    -\frac{1}{2}\sum_{i={\rm Re},{\rm Im}}\sum_{k}
    \left[\frac{h^{\rm NR}_{44,i}(t_k)-h^{\rm model}_{44,i}(t_k;\boldsymbol{\lambda})}{e_i(t_k)}\right]^2 ,
    \label{eq:likelihood}
\end{equation}
where the sum runs over the NR samples $t_k$ inside a time window that starts at a given analysis time, and ends at $140M$ after the $(2,2)$ peak. Finally, $e_i(t_k)$ is the NR error, which is assumed to be the same for all samples, equal to $10^{-4}$ in units of $rh/M$, for both the real and the imaginary parts, as conservatively estimated from the late-time noise floor. The priors of the sampled parameters are reported in Tab.~\ref{tab:priors}.

\begin{table}[t]
\centering
\begin{tabular}{lc}
\toprule
parameter & prior \\
\midrule
$c_{3,44}^\phi$ & $[0.05,\,12]$ \\
$\tsig$ & $[4,\,20]$ \\
$\wsig$ & $[0.5,\,15]$ \\
$\phi_S$ & $[-10,\,2\pi]$ \\
$\phi_{\rm mrg}$ & $[0,\,2\pi]$ \\
\bottomrule
\end{tabular}
\caption{Uniform priors of the local fits performed with \texttt{bayRing}.}
\label{tab:priors}
\end{table}

\subsection{Global fits}
\label{sec:global-fits}

As a next step, every quantity calibrated on NR is promoted to a closed-form function of $(\delta,\chi_+,\chi_-)$ with a hierarchical fitting procedure similar to that of the \texttt{IMRPhenomXAS} model~\cite{Pratten:2020fqn}, using as local values the posterior medians of the fits on the single simulations.
Given a quantity $p$ for which we perform the global fit, we can write its fitting version as
\begin{equation}
    \hat{p}(\delta,\chi_+,\chi_-)=\hat{p}_{\rm NS}(\delta)+\hat{p}_{\rm EQ}(\chi_+)-p_{\rm EQ}(0)+\Delta_{\hat{p}}(\delta,\chi_+,\chi_-),
    \label{eq:hierarchy}
\end{equation}
where $p$ is the logarithm of the parameter for $c_{3,44}^\phi$, $\tsig$ and $\wsig$, and the parameter itself for $\phi_S$ and $a_l$, while $\hat{p}_{\rm EQ}$ is fitted on the equal-mass, equal-spin calibration simulations, $\hat{p}_{\rm NS}$ on the non-spinning ones and $\Delta_{\hat{p}}$ on those with generic masses and spins. Notice that the subtraction of $p_{\rm EQ}(0)$ avoids double counting the $(q,\chi)=(1,0)$ point, and every term of $\Delta_p$ vanishes on both one-dimensional sequences, so that Eq.~\eqref{eq:hierarchy} reduces to $p_{\rm NS}$ for zero spins and to $p_{\rm EQ}$ for equal masses and equal spins. 
Since the equal-mass, equal-spin simulations cover $-0.475\leq{\normalcolor\chi_+}\leq0.30$, to avoid extrapolating the polynomial beyond its calibration data, outside this range $\hat p_{\rm EQ}({\normalcolor\chi_+})$ is evaluated at the nearest boundary.
This affects 85 of the simulations with generic spins. Note that since the fit of $a_l$ along this sequence is a constant (see Sec.~\ref{sec:asymptote}), this choice only affects the four early-time parameters.
The three terms of Eq. \eqref{eq:hierarchy} are then obtained as follows.

\begin{itemize}

\item \emph{Equal-mass, equal-spin.}
Along this sequence, we model the spin dependence with a polynomial of degree at most three in $\chi_+=\chi/2$,
\begin{equation}
    p_{\rm EQ}(\chi_+)
    = \sum_{j=0}^{3} a_j^{(p)} \chi_+^j ,
    \label{eq:eq-fit}
\end{equation}

For each possible subset, the coefficients are obtained by weighted least squares, with weights $w_i=1/\sigma_i^2$, where $\sigma_i^2$ is the posterior variance of the local value measured for the $i$-th simulation. We compare the different subsets using the leave-one-out error
\begin{equation}
    \epsilon_{\rm LOO}^2
    = \frac{1}{N}\sum_{i=1}^{N}
    w_i\left(p_i-\hat p_{-i}\right)^2 ,
    \label{eq:loo-error}
\end{equation}
where $p_i$ is the local value measured for the $i$-th of the $N$ calibration simulations, and $\hat p_{-i}$ is the value predicted at the same point by a fit constructed after removing that simulation. Among the subsets with $\epsilon_{\rm LOO}$ within 10\% of the minimum, we retain the one with the smallest number of terms.

\item \emph{Non-spinning.}
Along the non-spinning sequence, the fit is required to match the equal-mass result at $\delta=0$, and we write
\begin{equation}
    p_{\rm NS}(\delta)
    = p_{\rm EQ}(0) + \sum_k b_k^{(p)}\delta^k ,
    \label{eq:ns-fit}
\end{equation}
with at most five powers selected in the range $2\leq k\leq8$.
We leave out the linear term because its derivative with respect to $\nu$ diverges at equal masses, which in our tests produced an unconstrained dip of $\phi_S$ between $q=1$ and $q=1.25$, and we stop at five powers to prevent overfitting. The powers are selected with the same leave-one-out criterion used for the equal-mass, equal-spin sequence. For $c_3^\phi$, $\tsig$, and $\phi_S$, the selected fits involve coefficients with large magnitudes and alternating signs, reflecting the narrow structure at $1<q<2$, close to the minimum of the linear-mode asymptote discussed in Sec.~\ref{sec:asymptote}. For $\wsig$, the same procedure selects five powers and produces oscillations between neighboring calibration points. We therefore restrict its fit to at most two powers with $k\leq3$. These prescriptions apply to the four early-time parameters. For the late-time amplitude $a_l$, the non-spinning fit is instead performed on the real and imaginary parts of a complex amplitude, as described in Sec.~\ref{sec:asymptote}, and includes the linear term in $\delta$.

\item \emph{Generic aligned spins.}
The remaining dependence on generic masses and spins is described by $\Delta_p$. Candidate terms are chosen from
$\chi_+^i\delta^k$ ($i=1,2,3$, $k=1,\dots,4$),
$\chi_-\,\delta^k$ and $\chi_+\chi_-\,\delta^k$ ($k=1,3$),
and $\chi_-^2\delta^k$ ($k=0,2$), and selected through forward stepwise regression.
Starting from $\Delta_p=0$, at each step we add the term that gives the largest reduction of the cross-validation error. In this case, rather than leaving out one simulation at a time as in Eq.~\eqref{eq:loo-error}, we divide the calibration set into five groups according to mass ratio and perform the fit on four groups while testing it on the fifth. Grouping simulations with similar $q$ prevents sets of closely spaced configurations from carrying disproportionate weight in the validation. The procedure is repeated over the five possible choices of the validation group, using weights $(A_q/a_l)^2$ for the four early-time parameters (see Sec.~\ref{sec:early-time-parameters}). The fits of $a_l$, both along the two one-dimensional sequences and for generic spins, are instead unweighted.
A new term is retained only if it reduces the cross-validation error by at least 3\%, so that additional coefficients are introduced only when they give a substantial improvement, up to a maximum of eight terms. In practice, the procedure stops after one or two terms for the four early-time parameters and after five terms for $a_l$, so that the maximum is never reached.

\end{itemize}

\subsection{Time-domain mismatch computation}
\label{sec:td_mismatch}

To quantify the agreement between model predictions and NR
waveforms, we use the time-domain mismatch introduced in
Refs.~\cite{Isi:2021iql,Siegel:2024jqd,Crescimbeni:2025ytx}.
Following the notation of Ref.~\cite{Crescimbeni:2025ytx},
we first compute the noise autocovariance function (ACF)
from the one-sided detector noise power spectral density
(PSD), $S(f)$, as
\begin{equation}
    \rho(k) = \frac{1}{2T}
    \sum_{j=0}^{N-1}
    S(|f_j|) e^{2\pi i jk/N}\,,
    \label{eq:acf_from_psd}
\end{equation}
where $k$ denotes the discrete time lag, $N$ is the number of samples used in the discrete Fourier transform, $T=N\Delta t$, $\Delta t$ is the sampling interval, and $f_j$ are the discrete Fourier frequencies with spacing $\Delta f=1/T$.
Given a time interval
\begin{equation}
t\in[t_{\rm start},t_{\rm end}]
\label{eq:t_window}
\end{equation}
containing $N_{\rm trunc}$ samples, we construct an acyclic
estimate of the ACF by retaining its first $N_{\rm trunc}$
elements, i.e.,
$\rho^A(k)=\rho(k)$ for $k=0,\ldots,N_{\rm trunc}-1$,
with $N\gg N_{\rm trunc}$.
Assuming stationary noise, the corresponding acyclic
covariance matrix is then given by
\begin{equation}
C^A_{ij}=\rho^A(|i-j|)
\end{equation}
with $i,j=0,\ldots,N_{\rm trunc}-1$.
The noise-weighted time-domain inner product between two
real-valued signals $x$ and $y$ is thus defined as
\begin{equation}
    \langle x|y\rangle_{\rm tr}
    =
    \sum_{i,j=0}^{N_{\rm trunc}-1}
    x_i \left[(C^A)^{-1}\right]_{ij} y_j\,,
    \label{eq:td_inner_product}
\end{equation}
where $x_i$ and $y_i$ denote the waveform samples within
the selected time interval.
Since each multipole is a complex function, so that $h_{\ell m}=h_{\ell m}^{\rm R}+i\,h_{\ell m}^{\rm I}$, we extend Eq.~\eqref{eq:td_inner_product} to complex signals as
\begin{equation}
\begin{aligned}
    (a|b)_{\rm tr}
    &=
    \sum_{i,j=0}^{N_{\rm trunc}-1}
    a_i \left[(C^A)^{-1}\right]_{ij} b_j^{*}\\
    &=
    \langle a^{\rm R}|b^{\rm R}\rangle_{\rm tr}+\langle a^{\rm I}|b^{\rm I}\rangle_{\rm tr}
    +i\left(\langle a^{\rm I}|b^{\rm R}\rangle_{\rm tr}-\langle a^{\rm R}|b^{\rm I}\rangle_{\rm tr}\right),
\end{aligned}
    \label{eq:td_complex_inner_product}
\end{equation}
whose norm $(a|a)_{\rm tr}=\langle a^{\rm R}|a^{\rm R}\rangle_{\rm tr}+\langle a^{\rm I}|a^{\rm I}\rangle_{\rm tr}$ is real.
We finally define the mismatch between a model waveform multipole
$h^{\rm model}_{\ell m}$ and its NR counterpart
$h^{\rm NR}_{\ell m}$ as
\begin{equation}
    \mathcal{M}^{(\ell,m)}
    =
    1-
    {\rm Re}\,
    \frac{
        (h^{\rm model}_{\ell m}
        |h^{\rm NR}_{\ell m})_{\rm tr}
    }{
        \sqrt{
        (h^{\rm model}_{\ell m}
        |h^{\rm model}_{\ell m})_{\rm tr}
        (h^{\rm NR}_{\ell m}
        |h^{\rm NR}_{\ell m})_{\rm tr}
        }
    }\,,
    \label{eq:td_mismatch}
\end{equation}
which is the time-domain analogue of the unfaithfulness of Ref.~\cite{Nagar:2020pcj}.

In practice, as was also done in Ref. \cite{Crescimbeni:2025ytx}, both the model and NR are referred to the peak of the $(2,2)$ mode, which replaces the maximization over the time shift, while the phase is set by $\phi_{\rm mrg}$, which is sampled in the fit, and the mismatch is computed on the pointwise median  of the posterior waveforms, taken separately for their real and imaginary parts.
We compute the noise covariance from the Advanced LIGO design sensitivity curve \texttt{aLIGODesignSensitivityT1800044}~\cite{LIGOT1800044}, and we convert the waveforms from geometric to physical units using the mass and distance given in Sec.~\ref{sec:mismatches}.

\section{Results}
\label{sec:results}
In this section, we present the main results of our work. Furthermore, we highlight the different steps as follows.

\begin{itemize}

    \item The late-time amplitude $a_{l}$ (see Eq. \eqref{eq:late-time-asymptote-constraint}) is measured on each simulation (local fits) and fitted across the parameter space $(\delta,\chi_+,\chi_-)$ (global fits). As it was discussed in Eq. \eqref{eq:c1A-c4A-modelE}, this constraint will fix both $c_{1,44}^A$ and $c_{4,44}^A$. These results are presented in Sec.~\ref{sec:asymptote}.

    \item Having fixed $a_{l}$ to its global fits value, and having imposed the conditions of second-order perturbation theory as written in Eqs. \eqref{eq:quadratic-amplitude} \eqref{eq:quadratic-late-phase}, the four remaining parameters are fitted on each simulation, and as  $a_{l}$, they are fitted in the parameter space (see Sec.~\ref{sec:early-time-parameters}).

    \item The closed-form model is then compared with both training and validation NR simulations, leaving only $\phi_{\rm mrg}$ free (see Sec.~\ref{sec:mismatches}).

    \item The mismatches are also translated into the SNR at which the model becomes distinguishable from NR (Sec.~\ref{sec:indistinguishability}). In this last case, it is then possible that the model may produce systematic biases if used in an analysis.

\end{itemize}

\subsection{Late-time amplitude of the (4,4) waveform}
\label{sec:asymptote}

\begin{figure}
    \centering
    \includegraphics[width=1.0\linewidth]{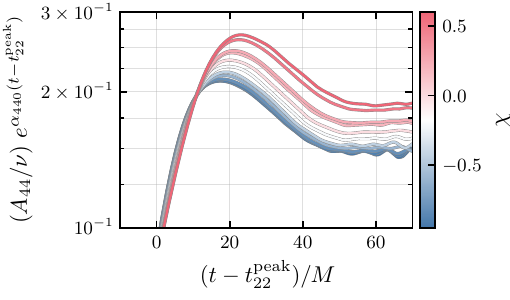}
    \includegraphics[width=1.0\linewidth]{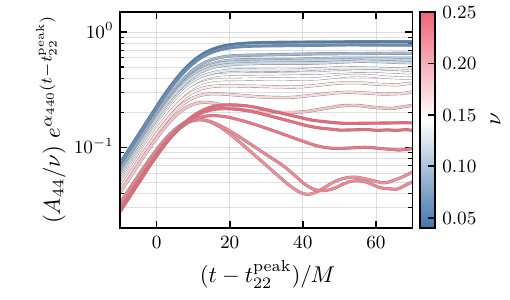}
    \caption{Amplitude of the NR $(4,4)$ mode rescaled by the decay of the $(4,4,0)$ mode as function of time, for the calibration simulations of the equal-mass, equal-spin (top panel) and non-spinning (bottom panel) simulations.}
    \label{fig:A44-rescaled}
\end{figure}

In Fig.~\ref{fig:A44-rescaled}, we show the amplitude of the NR $(4,4)$ mode, which is rescaled with the decay of the fundamental $(4,4,0)$ mode. The curves are shown for the equal-mass, equal-spin (top panel) and non-spinning simulations (bottom panel). As expected, the quadratic mode is dominant close to equal masses and gets progressively suppressed as the symmetric mass ratio $\nu$ decreases, in agreement with the non-linear nature of the effect. We can notice that removing the decay exposes the dynamical nature of the orbitally driven post-merger transient~\cite{DeAmicis:2025xuh,DeAmicis:2026wqd}: the curves evolve in time mostly in the first $\sim20M$ after merger, where the quadratic mode is largest, and then approach a plateau. The quadratic coupling is typically visible as a decrease in the rescaled amplitude due to destructive interference between the linear and quadratic modes, whereas without this coupling the rescaled amplitude generally grows monotonically. Since $2\alpha_{220}>\alpha_{440}$, the ratio between the quadratic and the linear $(4,4,0)$ contributions decays exponentially in time, with an e-folding time of $\simeq13M_f$, so that close to the minimum of $a_l$, where $A_q/a_l$ is large (see Sec.~\ref{sec:mismatches}), the quadratic mode takes longer to become subdominant. For non-spinning binaries with $q\simeq2$, the quadratic term of the model is still larger than the linear one $20M$ after the $(2,2)$ peak, and is $\simeq15\%$ of it at $50M$, against $\simeq6\%$ at $q=1$.
Notice that, in the bottom panel, the quadratic mode is particularly enhanced for $\nu\approx0.22$--$0.23$ ($q\approx1.8$--$2$), where the amplitude has the maximum slope in time, and later settles to a nearly constant value. However, since these curves have the smallest late-time amplitude of the sequence, the late-time numerical noise is more visible.

As a first step of the calibration procedure of the model introduced in Sec. \ref{sec:eob-postmerger}, we extract the plateau on each simulation by fitting the NR waveform with \texttt{bayRing} (see Eq. \eqref{eq:likelihood}) a single damped sinusoid with the frequency of the $(4,4,0)$ QNM. The fitting is performed from $50M$ after the peak of the $(2,2)$ mode.
Hence, the late-time amplitude is given by (see Eq. \eqref{eq:late-time-asymptote-constraint})
\begin{equation}
    a_{l}=\frac{A_{440}}{\nu}\,e^{-\alpha_{440}\Delta T_{44}/M_f}.
    \label{eq:ainf-measured}
\end{equation}
where $A_{440}$ is the amplitude of this fit referred to the $(2,2)$ peak and $\Delta T_{44}=t_{44}^{\rm peak}-t_{22}^{\rm peak}$.
As a test of the robustness of the starting time choice, we further performed the fit at $60M$, which changes the median $a_{l}$ by $\approx1$\%, and by more than 10\% in ten simulations, all with $1.8\lesssim q\leq2$ ($\nu\approx0.22$--$0.23$), and five with generic spins. These simulations are at the minimum of $a_l$, where the late-time $(4,4)$ signal is weakest: for all but one of them, the posterior of the fit at $60M$ extends to vanishing amplitudes and contains the value obtained at $50M$, so that the change is within the statistical uncertainty of the later fit. Adding a free quadratic $(2,2,0)\times(2,2,0)$ term to both fits does not reduce it, except for the simulation with the largest remnant spin ($\chi_f\simeq0.92$), where the change disappears once the quadratic term is included.

\begin{figure}[tb]
    \centering
    \includegraphics[width=\linewidth]{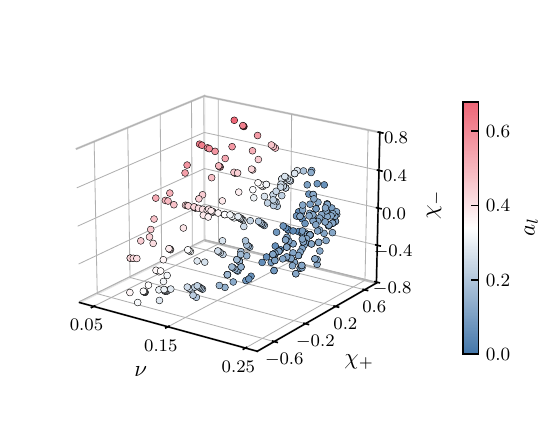}
    \caption{Local fit median values of the late-time amplitude $a_{l}$ across the parameter space $(\nu,\chi_+,\chi_-)$.}
    \label{fig:asymptote-fits}
\end{figure}

\begin{figure}[tb]
    \centering
    \includegraphics[width=\linewidth]{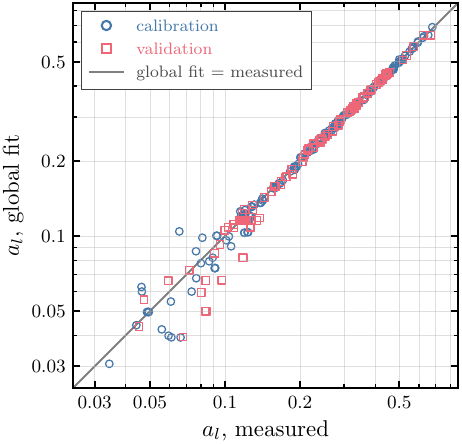}
    \caption{Local vs global fit values of $a_{l}$ for all the considered SXS simulations, for the calibration (blue circles) and validation (red squares) simulations. The 45-degree line states the expected trend, indicating the ideal goodness of the global fit.}
    \label{fig:asymptote-global}
\end{figure}

We then perform the global fit with the procedure of Sec.~\ref{sec:global-fits}: the two one-dimensional sequences of equal mass-equal spin and non-spinning are first performed, giving as result
\begin{equation}
\begin{cases}
    a_{l}^{\rm EQ}(\chi_+) = 0.11559\\
    a_{l}^{\rm NS}(\nu) = \left|C_0+\Delta_R+i\Delta_I\right|
\label{eq:ainf-ns_eq}
\end{cases}
\end{equation}
where the leave-one-out criterion of Eq.~\eqref{eq:loo-error} selects a constant along the equal-mass, equal-spin sequence, and we find:
\begin{equation}
\begin{cases}
C_0 = 0.11559\,e^{0.7403\,i},
\\[1ex]
\Delta_R =
\begin{aligned}[t]
&0.20580\,\,\delta -1.92885\,\,\delta^{2}
\\
&+1.89233\,\,\delta^{4} -0.89062\,\,\delta^{6},
\end{aligned}
\\[2ex]
\Delta_I =
\begin{aligned}[t]
&0.19481\,\,\delta -1.61246\,\,\delta^{2}
\\
&+1.88690\,\,\delta^{3} -0.51136\,\,\delta^{5}.
\end{aligned}
\end{cases}
\label{eq:ainf-ns-components}
\end{equation}

Notice that the non-spinning fit is not performed directly on $a_l$, because along this sequence, the amplitude of the $(4,4,0)$ mode has a narrow minimum around $q\simeq2$, while its phase relative to twice that of the $(2,2,0)$ mode,
\begin{equation}
    \Delta\phi=\phi_{440}-2\phi_{220},
\end{equation}
varies from about $2.4\,$rad at $q=1$ to approximately zero for $q\gtrsim3$. It is therefore more convenient to consider the corresponding complex amplitude
\begin{equation}
    C=a_l e^{i(\pi-\Delta\phi)},
\end{equation}
which phase goes from about $0.74\,$rad at $q=1$ to approximately $\pm\pi$ for $q\gtrsim3$, as $C_0$ in Eq.~\eqref{eq:ainf-ns-components}.
As $q$ varies, $C$ passes close to the origin of the complex plane. The minimum of $a_l=|C|$ is therefore associated with a rapid change of the modulus, while the real and imaginary parts of $C$ remain smooth functions of $\delta$. Hence, we fit $\Delta_R$ and $\Delta_I$ separately along the non-spinning sequence. The non-spinning amplitude $a_l^{\rm NS}$ is then obtained from the modulus of the fitted complex amplitude, as given in Eq.~\eqref{eq:ainf-ns_eq}. For generic masses and spins, we instead find
\begin{equation}
a_{l}=
\begin{aligned}[t]
&a_{l}^{\rm NS}(\nu)+a_{l}^{\rm EQ}(\chi_+)-a_{l}^{\rm EQ}(0)\\
&+0.3872\,\,\chi_-\,\delta +0.3124\,\,\chi_+^{2}\,\delta
\\
&-0.1617\,\,\chi_+\,\delta^{2} -0.2030\,\,\chi_+\,\chi_-\,\delta^{3}
\\
&+0.1277\,\,\chi_+^{3}\,\delta.
\end{aligned}
\label{eq:ainf-generic}
\end{equation}

In Fig.~\ref{fig:asymptote-fits}, we show the measured asymptote across the parameter space, which shows a smooth trend, especially on the $\nu$ direction, and in Fig.~\ref{fig:asymptote-global} the global fit of Eq.~\eqref{eq:ainf-generic} against the value measured on each simulation. The median error of the fit is 1.1\% on the calibration and 1.1\% on the validation simulations, while for generic spin it is 1.6\% for calibration and 1.4\% for validation. The error exceeds 10\% in 36 simulations, 21 of calibration and 15 of validation, all with generic spins, $1.25\leq q\lesssim2.4$ and $a_{l}<0.12$, and 32 of them are in the region around the minimum of the asymptote, $1.3<q<2.6$, where the median error is 13\% and the measurement itself is less robust. As an independent check, in App.~\ref{app:qnm_fits} we compare $a_{l}$ with the amplitude of the $(4,4,0)$ mode of the \texttt{jaxqualin} fits of Ref.~\cite{Cheung:2023vki}, finding an overall consistent agreement.

Having extracted the late-time amplitude value $a_{l}$, we can thus constrain $c_{1,44}^A$ and $c_{4,44}^A$, as stated in Eq. \eqref{eq:c1A-c4A-modelE}.

\subsection{Early-time parameters}
\label{sec:early-time-parameters}
We then perform a \texttt{bayRing} analysis on the remaining model parameters
\begin{equation}
    \boldsymbol{\lambda}=(c_{3,44}^\phi,\tsig,\wsig,\phi_S,\phi_{\rm mrg})
    \label{eq:model_parameters}
\end{equation}
for each SXS simulation, starting from the peak of the (4,4) mode. As previously stated, we fix the late-time amplitude to its global fit estimate of Eq. \eqref{eq:ainf-generic}, while the late-time amplitude and phases are fixed from the predictions of second-order perturbation theory (see Sec. \ref{sec:late-time-conditions}).
Once constructed the local fits, we build the global fits with the same procedure of Sec. \ref{sec:global-fits}, and we present the results below.

\subsubsection{Equal-mass, equal-spin}

\begin{figure}[t]
    \centering
    \includegraphics[width=\linewidth]{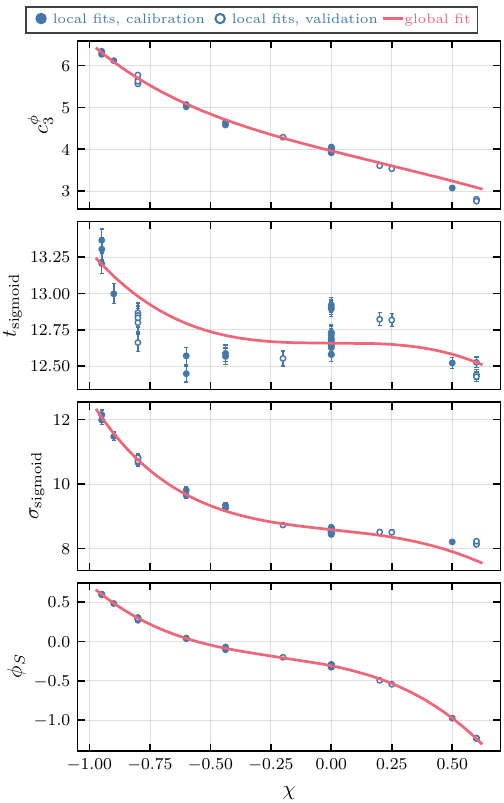}
    \caption{Results of the equal-mass, equal-spin subset: the blue dots indicate the local fit posterior median values with 90\% credible intervals. The filled and empty dots indicate, respectively, the calibration and the validation sets. In red, it is instead reported the global fit estimate of the calibrated parameters.}
    \label{fig:params-eq}
\end{figure}

The coefficients of $p_{\rm EQ}(\chi_+)$ are reported in Tab.~\ref{tab:eq-coefficients}, showing at most cubic trends on the spin value.
The fits on the calibration simulations, and the validation ones are instead plotted in Fig.~\ref{fig:params-eq}. We find in general smooth trends of the local fit values over the spin direction, except close to the maximum spins. Also, at zero spin there are 16 simulations of the same binary, whose local values differ by a few per cent, more than their posterior widths. We verified that this artifact is not caused by the numerical resolution level, hence it is attributable to intrinsic simulation systematics.

\begin{table}[b]
\centering
\begin{tabular}{lcccc}
\toprule
 & 1 & $\chi_+$ & $\chi_+^2$ & $\chi_+^3$ \\
\midrule
$\ln c_3^\phi$ & $+1.3768$ & $-0.7329$ & -- & $-1.0985$ \\
$\ln t_{\rm sigmoid}$ & $+2.5384$ & -- & -- & $-0.3910$ \\
$\ln\sigma_{\rm sigmoid}$ & $+2.1502$ & $-0.1829$ & -- & $-2.3664$ \\
$\phi_S$ & $-0.3087$ & $-1.2489$ & $-3.2186$ & $-9.6944$ \\
\bottomrule
\end{tabular}
\caption{Coefficients $a_k^{(p)}$ of the equal-mass, equal-spin fits, see Eq. \eqref{eq:eq-fit}.}
\label{tab:eq-coefficients}
\end{table}

\subsubsection{Non-spinning}

\begin{figure}[t]
    \centering
    \includegraphics[width=\linewidth]{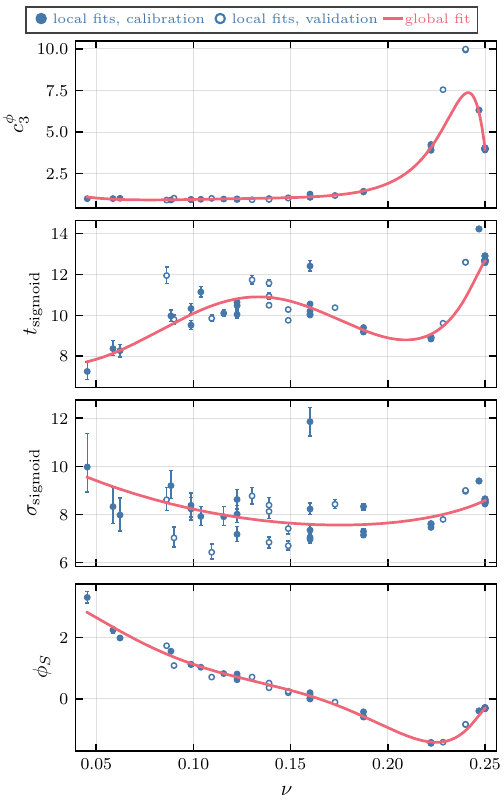}
    \caption{Same as Fig.~\ref{fig:params-eq}, but for the non-spinning case.}
    \label{fig:params-ns}
\end{figure}

For the non-spinning set, the aim is to fit the coefficients $b_k^{(p)}$ of Eq.~\eqref{eq:ns-fit}, whose values are reported in Tab.~\ref{tab:ns-coefficients}, while the fit behaviours as a function of $\nu$ are shown in Fig.~\ref{fig:params-ns}.
As the amplitude of the quadratic mode relative to the linear one decreases with the mass ratio for $q\gtrsim2$ (see lower panel of Fig.~\ref{fig:A44-rescaled}), we find that at high mass ratios, the parameters of the quadratic mode are less constrained, as shown by the wider posteriors in Fig.~\ref{fig:params-ns}. On the contrary, approaching at $\nu=0.25$, the fits are performed such that they converge with the value of the case of equal-mass, equal-spin, for $\chi=0$.

\begin{table*}[t]
\centering
\begin{tabular}{lcccccc}
\toprule
 & $\,\delta^{2}$ & $\,\delta^{3}$ & $\,\delta^{4}$ & $\,\delta^{5}$ & $\,\delta^{6}$ & $\,\delta^{7}$ \\
\midrule
$\ln c_3^\phi$ & $+79.793$ & $-504.569$ & $+1106.961$ & $-1050.652$ & $+368.799$ & -- \\
$\ln t_{\rm sigmoid}$ & -- & $-45.318$ & $+170.387$ & $-213.534$ & $+88.155$ & -- \\
$\ln\sigma_{\rm sigmoid}$ & $-1.275$ & $+1.553$ & -- & -- & -- & -- \\
$\phi_S$ & -- & $-309.225$ & $+1612.027$ & $-3115.619$ & $+2661.918$ & $-844.850$ \\
\bottomrule
\end{tabular}
\caption{Coefficients $b_k^{(p)}$ of the non-spinning fits, see Eq.~\eqref{eq:ns-fit}.}
\label{tab:ns-coefficients}
\end{table*}

\subsubsection{Generic aligned spins}

\begin{figure*}[tb]
    \centering
    \includegraphics[width=\linewidth]{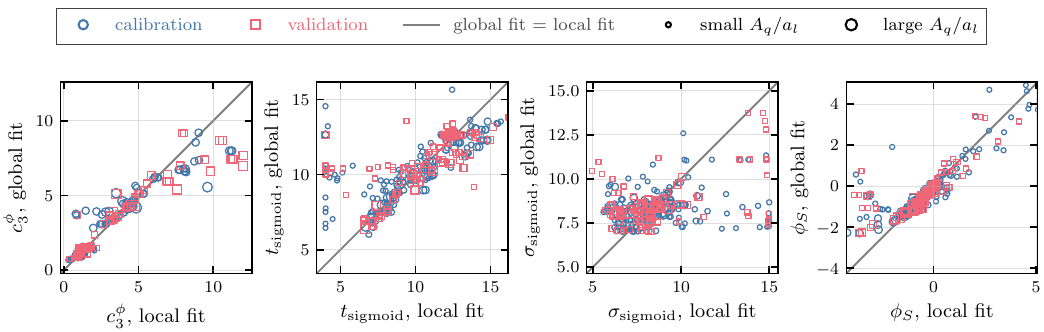}
    \caption{Results from the generic aligned spin subset: we report the global fits against the local median values of the calibrated parameters (blue) and the validated ones (red). The marker size grows with the amplitude ratio of the quadratic mode to the linear one, controlled by the ratio $A_q/a_{l}$.}
    \label{fig:params-generic}
\end{figure*}

We then present the results of the fitting coefficients of $\Delta_p$.
The four parameters are weighted with the square of the amplitude ratio $A_q/a_{l}$, so that simulations where the quadratic mode is small, and its activation is unconstrained, do not drive the fits.
The selected terms are
\begin{equation}
\begin{cases}
\Delta_{c_3^\phi}
=
1.4389\,\,\chi_+\,\delta,
\\[2ex]

\Delta_{t_{\rm sigmoid}}
=
2.6237\,\,\chi_+\,\delta -4.1827\,\,\chi_-\,\delta^{3},
\\[2ex]

\Delta_{\sigma_{\rm sigmoid}}
=
3.3785\,\,\chi_+\,\delta -4.2318\,\,\chi_+\,\delta^{2},
\\[2ex]

\Delta_{\phi_S}
=
13.6592\,\,\chi_+\,\delta^{4}.
\end{cases}
\label{eq:generic-terms}
\end{equation}
Fig.~\ref{fig:params-generic} compares the global fits with the local ones. Where the quadratic mode matters, meaning that $A_q/a_{l}$ is roughly above its median, the median difference between local and global values is 0.10 in $\ln c_3^\phi$, 0.06 in $\ln\tsig$, 0.05 in $\ln\wsig$ and 0.09~rad in $\phi_S$ on the calibration set, while 0.11, 0.05, 0.08 and 0.10~rad on the validation set. Albeit for some of the fitted parameters, the global vs local points trend does not describe a 45-degree line, we will show in the next subsections that the new model is still more accurate than the original \texttt{TEOBPM} model when we impose the global fits of the above equations. When a global value falls outside the prior of Tab.~\ref{tab:priors}, we set it to the nearest bound, which does not happen for any of the simulations considered here.

These results also motivate setting $c_{4,44}^\phi=c_{3,44}^A=0$ in the \texttt{TEOBPM} ansatz. 
First, although leaving $c_{4,44}^\phi$ free lowers the mismatch of the local fits by about 15\%, it generates a strong degeneracy with $c_{3,44}^\phi$ that lowers the quality of the global fits.
This indicates overfitting at the local level, and calls for an improved ansatz in future calibrations.
Instead, leaving $c_{3,44}^A$ free does not significantly change the fits, while at the same time generating a degeneracy with $\tsig$, risking to contaminate the clean physical interpretation of quadratic modes at late times, which we wish to preserve.

\subsection{Mismatches between models and numerical relativity simulations}
\label{sec:mismatches}

We now compare the $(4,4)$ mode of three models against NR simulations: the standard \texttt{TEOBPM} model of Ref.~\cite{Nagar:2020pcj}, the present model of Eq.~\eqref{eq:h44-full-model}, and, as a reference outside the \texttt{TEOBResumS} family, \texttt{SEOBNRv5HM}~\cite{Pompili:2023tna}, the most recent publicly available aligned-spin model of the \texttt{SEOBNR} family (accessed via \texttt{pySEOBNR-v0.3.7}~\cite{Mihaylov:2023bkc}), whose post-merger description uses fundamental QNMs, includes spherical--spheroidal mode mixing in the $(3,2)$ and $(4,3)$ harmonics, and omits quadratic modes.
For our model, we consider both mismatches from the local fits, with parameters measured in each simulation, and the ones from the closed-form model, in which we fix every parameter from the global fit, leaving $\phi_{\rm mrg}$ free, while $\phi_{22}^{\rm mrg}$ is fixed as described in Sec.~\ref{sec:late-time-conditions}. For mismatches, we quote results for representative GW150914-like values of the total mass, $M=62M_{\odot}$, used to convert the waveforms in units of the total mass to physical units, and of the luminosity distance, $d_L=410\,{\rm Mpc}$~\cite{Abbott:2016blz}.

\begin{figure*}[tb]
    \centering
    \includegraphics[width=\linewidth]{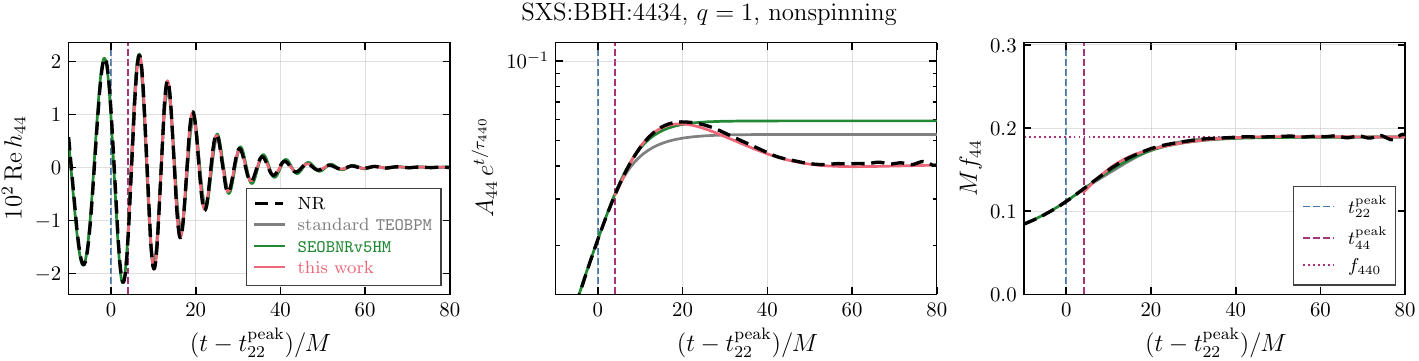}
    \includegraphics[width=\linewidth]{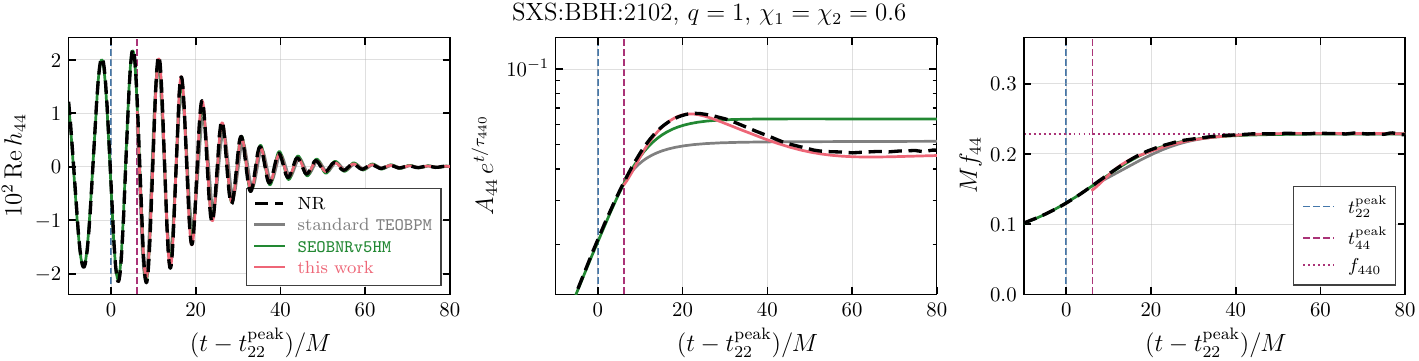}
    \includegraphics[width=\linewidth]{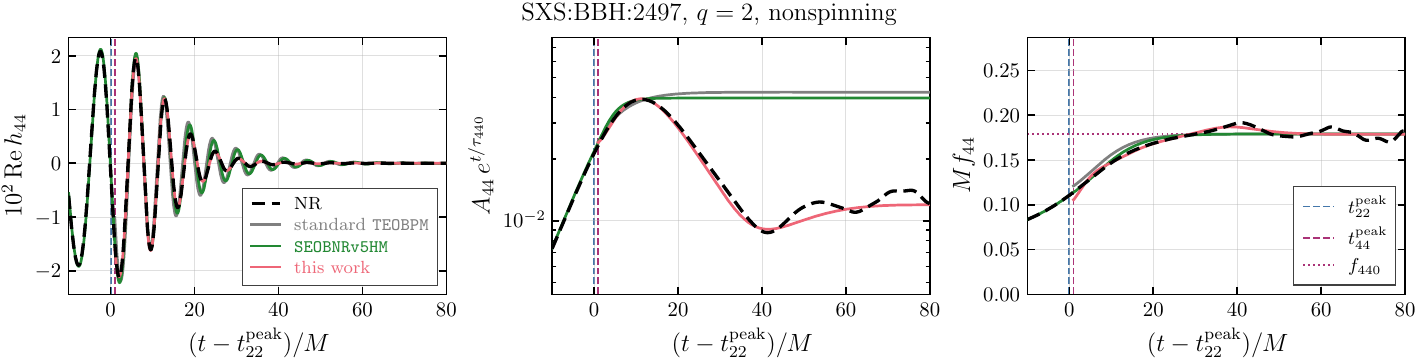}
    \caption{$(4,4)$ waveform of three representative simulations, with NR in black, the standard \texttt{TEOBPM} model in grey, \texttt{SEOBNRv5HM} in green, and the closed-form model of this work in red. From top to bottom: SXS:BBH:4434 ($q=1$, non-spinning), SXS:BBH:2102 ($q=1$, $\chi_1=\chi_2=0.6$) and SXS:BBH:2497 ($q=2$, non-spinning). For each case, the panels show, from left to right, the real part of the mode, its amplitude rescaled by the decay time of the $(4,4,0)$ mode, and its instantaneous frequency, with the frequency of the $(4,4,0)$ mode as a dotted line. The vertical lines mark the peak of the $(2,2)$ mode (blue) and the peak of the $(4,4)$ mode (purple), where the \texttt{TEOBPM} models and the mismatch computation start. For the three cases, from top to bottom, the mismatch decreases, when augmenting the quadratic mode on the standard \texttt{TEOBPM}, from $6.9\times10^{-3}$ to $2.6\times10^{-4}$, from $3.1\times10^{-2}$ to $1.4\times10^{-3}$ and from $4.0\times10^{-2}$ to $3.1\times10^{-4}$, respectively. The mismatch of \texttt{SEOBNRv5HM} is $2.9\times10^{-3}$, $1.9\times10^{-3}$ and $8.2\times10^{-3}$, respectively. More cases are shown in App.~\ref{app:reconstructions}.}
    \label{fig:reconstruction}
\end{figure*}

First, we show some representative cases of the waveform reconstructions in Fig.~\ref{fig:reconstruction}. We can notice that the standard \texttt{TEOBPM} model and \texttt{SEOBNRv5HM} both saturate at a constant value in the amplitude which is biased with respect to the NR trend, as they miss the modulation of the rescaled amplitude produced by the quadratic mode in the first $\sim20M$ after the peak. In contrast, the model of this work follows the NR simulation closely and reduces the mismatch by more than an order of magnitude in all three cases.

\begin{table*}[t]
\centering
\setlength{\tabcolsep}{3pt}%
\resizebox{\textwidth}{!}{%
\begin{tabular}{lccccc}
\toprule
 & simulations & standard \texttt{TEOBPM} & \texttt{SEOBNRv5HM} & this work, local fits & this work, closed-form model \\
\midrule
equal-mass, equal-spin & 25 / 11 & $6.1\times10^{-3}$ / $8.2\times10^{-3}$ & $2.0\times10^{-3}$ / $1.3\times10^{-3}$ & $1.8\times10^{-4}$ / $1.9\times10^{-4}$ & $1.9\times10^{-4}$ / $2.4\times10^{-4}$ \\
non-spinning ($q>1$) & 25 / 13 & $1.6\times10^{-3}$ / $1.7\times10^{-3}$ & $1.1\times10^{-3}$ / $1.0\times10^{-3}$ & $6.3\times10^{-5}$ / $7.1\times10^{-5}$ & $9.0\times10^{-5}$ / $2.0\times10^{-4}$ \\
generic aligned spins & 180 / 121 & $6.4\times10^{-3}$ / $6.6\times10^{-3}$ & $1.4\times10^{-3}$ / $1.4\times10^{-3}$ & $1.3\times10^{-4}$ / $1.3\times10^{-4}$ & $4.2\times10^{-4}$ / $4.6\times10^{-4}$ \\
\bottomrule
\end{tabular}}
\caption{mean of the mismatch of the $(4,4)$ mode, calibration / validation.}
\label{tab:mismatches}
\end{table*}

In Tab.~\ref{tab:mismatches}, we summarize the mismatches for the three sets of simulations.
In every set the closed-form model is more accurate than both the standard \texttt{TEOBPM} model and \texttt{SEOBNRv5HM}, and, as expected, less accurate than the local fits. The comparison between calibration and validation simulations, which tests the global fits for overfitting, is discussed below.

\begin{figure}[tb]
    \centering
    \includegraphics[width=\linewidth]{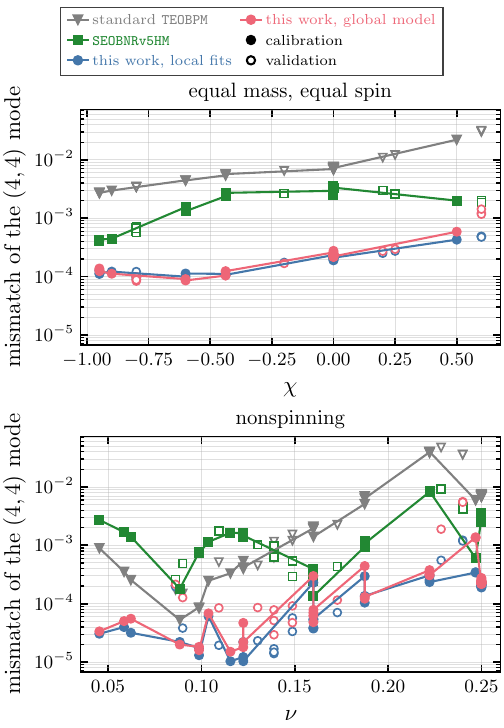}
    \caption{Mismatch along the equal-mass, equal-spin (top) and non-spinning (bottom) sequences. In grey, we denote the standard \texttt{TEOBPM}~\cite{Nagar:2020pcj}, while green denotes \texttt{SEOBNRv5HM}~\cite{Pompili:2023tna}, and blue and red denote the local and global fits of this work, respectively. Lines connect the filled calibration markers, while open markers show the validation simulations.}
    \label{fig:mismatch-sequences}
\end{figure}

Along the two one-dimensional sequences, shown in Fig.~\ref{fig:mismatch-sequences}, the closed-form model has a mean of the mismatch between $9.0\times10^{-5}$ and $2.4\times10^{-4}$ on the calibration and validation subsets, with individual simulations ranging from $1.5\times10^{-5}$ to $5.6\times10^{-3}$, and of $1.5\times10^{-4}$ over the two sequences, about a factor of 20 below the standard \texttt{TEOBPM}.
The non-spinning mismatch is largest at $1.25\leq q\leq2$, where it reaches $5.6\times10^{-3}$ at $q=1.5$ (SXS:BBH:3984, see Fig.~\ref{fig:reconstruction-app-1}), because there the late-time amplitude $a_{l}$ of the linear mode is smallest and the quadratic mode dominates the signal, and it is below the standard \texttt{TEOBPM} model up to $q=20$ for all simulations but one, SXS:BBH:2494 at $q\simeq9.5$, where it is $2.1\times10^{-4}$ against $1.7\times10^{-4}$.

\begin{figure}[tb]
    \centering
    \includegraphics[width=\linewidth]{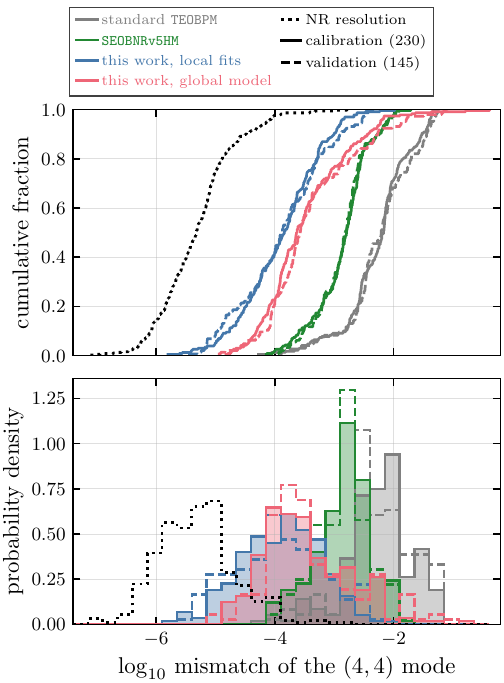}
    \caption{Mismatch distributions for all 375 SXS simulations. The top and bottom panels show the cumulative distributions and probability densities, respectively, for the models presented in Fig.~\ref{fig:mismatch-sequences}. Solid curves and filled histograms denote the 230 calibration simulations, and dashed curves denote the 145 validation simulations. The black dotted line shows the mismatch between the two highest resolutions of each simulation.}
    \label{fig:mismatch-generic}
\end{figure}

In Fig.~\ref{fig:mismatch-generic} instead, we show the distribution of the mismatch over all the considered SXS simulations.
For generic aligned spins, the local fits reach a mean of the mismatch of $\sim1.3\times10^{-4}$, a factor 50 below the standard \texttt{TEOBPM} model, and the closed-form model $\sim4.3\times10^{-4}$, a factor 15 below it and roughly a factor of 3 above the local fits.
In total, the global fit model is more accurate than the original one in 367 of the 375 simulations, and its mismatch exceeds $10^{-2}$ in 16 simulations, against 112 for the standard $\texttt{TEOBPM}$ model. More specifically, all of them have remnant spins $\chi_f>0.8$ or mass ratios $1.3<q<2.6$. We will discuss the limitations of the model at the end of this section.

Fig.~\ref{fig:mismatch-generic} also shows the numerical error of the simulations, estimated as the mismatch between the highest resolution of each simulation, which is the one used as data in every fit, and the next lower one, computed in the same way as for the models: the lower resolution is treated as a model, with the time origin at the peak of its own $(2,2)$ mode and a free overall phase, without any optimization over a time shift. Its mean is $4.8\times10^{-6}$, a factor 27 below the local fits and about 75 below the closed-form model. The same holds in the two regions where the model is least accurate, where the numerical error is $5.2\times10^{-6}$ at $1.3<q<2.6$ and $1.1\times10^{-5}$ at $\chi_f>0.8$.

Over all the simulations, \texttt{SEOBNRv5HM} lies between the two \texttt{TEOBPM} models, with a mismatch of $\sim1.4\times10^{-3}$, against $\sim5.6\times10^{-3}$ for the standard \texttt{TEOBPM} model and $\sim3.5\times10^{-4}$ for the closed-form model, and it is more accurate than the standard model in 342 simulations.
Furthermore, the closed-form model of our work presents an improvement with respect to \texttt{SEOBNRv5HM} by about a factor of 9 along the non-spinning and equal-mass, equal-spin, and of 3 for generic spins, with the largest difference at moderate remnant spins.
\texttt{SEOBNRv5HM} is instead more accurate for $\chi_f>0.8$, and has fewer outliers, with a mismatch above $10^{-2}$ in 9 simulations against 16 for our closed-form model.
Note, however, that \texttt{SEOBNRv5HM} is built to describe the complete inspiral-merger-ringdown signal, whereas our model is calibrated on this time window.

As a useful check, we also test the global fits on the validation simulations, which never enter the calibration.
Since the calibration and validation sets contain different fractions of equal-mass, equal-spin and non-spinning simulations, whose mismatches are generally lower than those of generic aligned-spin binaries, we do not compare the two sets as a whole. Instead, we compare calibration and validation separately for the two one-dimensional sequences and for generic spins, using a two-sample Kolmogorov--Smirnov test in each case.
Along the two sequences, the closed-form model has a mismatch of $1.3\times10^{-4}$ on the calibration and $2.2\times10^{-4}$ on the validation simulations, and for generic spins of $4.2\times10^{-4}$ and $4.6\times10^{-4}$, which lead to p=0.41 and 0.11, respectively.
In the generic-spin set, the calibration and validation simulations are described with comparable accuracy even by models that do not rely on the global calibration. In particular, the standard \texttt{TEOBPM} model yields mismatches of $6.4\times10^{-3}$ and $6.6\times10^{-3}$, respectively, with $p=0.48$, while the local fits yield $1.3\times10^{-4}$ and $1.3\times10^{-4}$, with $p=0.60$. Similarly, the loss of accuracy incurred by replacing the local fits with their closed-form expressions is comparable across the two sets, with means of the mismatch ratio $\mathcal{M}_{\rm global}/\mathcal{M}_{\rm local}$ of 3.1 and 3.5 for the calibration and validation
simulations, respectively, and $p=0.63$.
Along the two sequences, instead, the same ratio is 1.2 on the calibration and 1.9 on the validation simulations, with $p<0.01$. The largest differences are found where the validation simulations lie outside the range sampled by the calibration set: the equal-mass, equal-spin binaries with $\chi=0.6$, above the largest calibration spin $\chi=0.5$, where the closed-form model has a mismatch of $1.2$--$1.4\times10^{-3}$, and the non-spinning binaries at $q=1.5$ and $q\simeq1.83$ (SXS:BBH:2331, 3984 and 1354), between the calibration simulations at $q=1.25$ and $q=2$, where the parameters vary most rapidly and the mismatch reaches $5.6\times10^{-3}$, three to five times that of the local fits. The other non-spinning validation simulations with a large ratio, at $5\leq q\leq9$, have mismatches below $1.3\times10^{-4}$, so that the ratio is driven by the small mismatch of the local fits, below $4\times10^{-5}$.
Overall, we conclude that the global fits describe the validation simulations with comparable accuracy to those used for calibration within the region covered by the calibration set, while along the two sequences the accuracy degrades in the gaps of the calibration set, most notably for non-spinning binaries with $1.25<q<2$.

Finally, we discuss the limitations of our global fit model. We find less accuracy in two parameter regions, which contain all the 16 simulations with a mismatch above $10^{-2}$: (i) remnants with $\chi_f>0.8$, with almost all with an aligned primary spin $\chi_1>0.4$, since the simulations are at the boundary of the parameter space; (ii) $1.3<q<2.6$, where the linear $(4,4,0)$ amplitude has its minimum and the quadratic mode dominates the signal, with a median $A_q/a_{l}\simeq6$, against $\simeq2$ at $2.6<q\leq4.5$ and below 1 at $q>4.5$. The local fits are also least accurate there, with a mean mismatch of $10^{-3}$, ten times larger than at $2.6<q\leq4.5$, while the numerical error is $5\times10^{-6}$. The loss of accuracy thus comes from the description of the transition between the two modes, which the sigmoid captures less well when the quadratic mode dominates.
The largest mismatch is found where the two regions overlap, with 0.41 for SXS:BBH:2131, which has $q=2$, $\chi_1=\chi_2=0.85$, followed by 0.16 for SXS:BBH:3898, with $q=1.97$, $\chi_1=0.8$, $\chi_2=0.13$ and $\chi_f=0.87$. Of the remaining 14 simulations above $10^{-2}$, nine have $\chi_f\geq0.79$, with mismatches between 0.013 and 0.078, and five have $1.39\leq q\leq1.59$ and large spins of opposite sign, with mismatches between 0.013 and 0.017.
Outside the two regions, the global fit model has a mismatch of $1.9\times10^{-4}$ over the remaining 216 simulations with generic spins, against $6.7\times10^{-5}$ for the local fits and $3.9\times10^{-3}$ for the standard \texttt{TEOBPM} model.
Finally, where the quadratic mode is subdominant (i.e., where $A_q/a_{l}<1$, $q\gtrsim4.5$) the activation parameters of 29 simulations saturate at an edge of their priors, although this is expected, since the quadratic mode has no important contribution.

\subsection{Indistinguishability from numerical relativity}
\label{sec:indistinguishability}

\begin{figure}[tb]
    \centering
    \includegraphics[width=\linewidth]{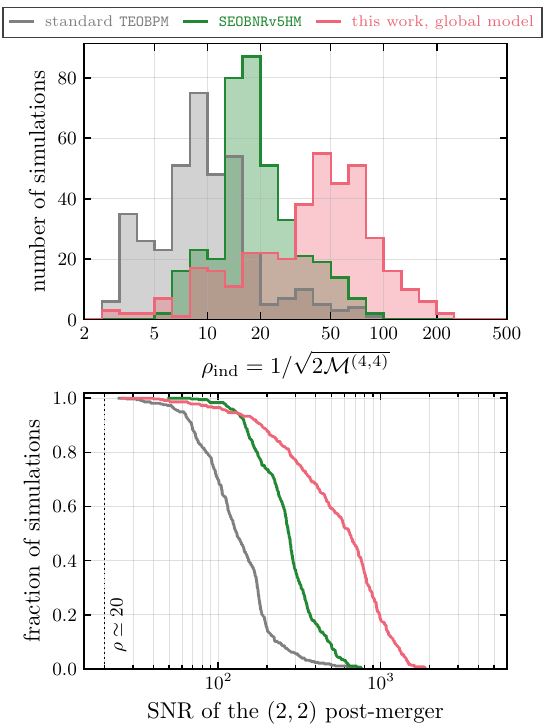}
    \caption{Top: distribution over all the considered SXS simulations of the SNR of the $(4,4)$ mode up to which the standard \texttt{TEOBPM} model, \texttt{SEOBNRv5HM} and our closed-form model are indistinguishable from NR, Eq.~\eqref{eq:indistinguishability}. Bottom: fraction of simulations for which the $(4,4)$ mode of the three models is indistinguishable from NR, as a function of the SNR of the $(2,2)$ post-merger of the same source. The vertical line on the bottom panel marks ${\rm SNR}=20$.}
    \label{fig:indistinguishability}
\end{figure}

In this section, we discuss the importance of our results in terms of distinguishability with respect to NR. A common rule of thumb to assess whether the errors of a waveform model bias parameter estimation is that, for a signal with a given SNR, the model and the corresponding NR waveform are indistinguishable if their mismatch satisfies the following relation~\cite{Flanagan:1997kp,Lindblom:2008cm}
\begin{equation}
  \mathcal{M} \lesssim \frac{1}{2\,{\rm SNR}^2}\,.
  \label{eq:indistinguishability}
\end{equation}

This criterion is sufficient but not necessary, and is therefore generally too conservative (see, e.g., Refs.~\cite{Chandramouli:2024vhw,Marsat:2026lisa}); moreover, its violation does not imply that the differences are measurable, since detectable effects may be confined to parameters of little interest~\cite{Thompson:2025hhc}.
Nonetheless, the criterion indicates that, for instance, events with a ringdown SNR of about 20, such as GW250114~\cite{LIGOScientific:2025rid, LIGOScientific:2025obp}, require $\mathcal{M}\lesssim 10^{-3}$ to be safe from waveform systematics.

In our case, the indistinguishability criterion for the $(4,4)$ harmonic can be written as
\begin{equation}
    \rho_{44} \lesssim \rho_{44}^{\rm ind}
    \equiv \frac{1}{\sqrt{2\mathcal{M}^{(4,4)}}},
    \label{eq:ind_2}
\end{equation}
where $\rho_{44}$ is the SNR of the $(4,4)$ harmonic. The upper panel of Fig.~\ref{fig:indistinguishability}
shows the distribution of $\rho_{44}^{\rm ind}$ over all
the considered SXS simulations, whose median increases from 9 for the standard \texttt{TEOBPM} model and 18 for \texttt{SEOBNRv5HM} to 45 for the closed-form model. Hence, the inclusion of the quadratic mode allows the model to satisfy the indistinguishability criterion at higher SNRs.

However, since the $(4,4)$ harmonic typically carries only a small fraction of the SNR of the post-merger signal, we express the indistinguishability criterion of Eq. \eqref{eq:ind_2} in terms of the SNR of the dominant $(2,2)$ harmonic. To do so, we first compute, for each NR simulation, the optimal SNR of both harmonics from their respective amplitude peaks with \texttt{bayRing}. As a consequence, the ratio $r_{44}\equiv\rho_{44}/\rho_{22}$ has a median value of $0.069^{+0.054}_{-0.020}$, where the errors give the 16th--84th percentile range over the simulations.
Thus, requiring $\rho_{44}\lesssim\rho_{44}^{\rm ind}$ yields
\begin{equation}
    \rho_{22}\lesssim\rho_{22}^{\rm ind}
    \equiv\frac{\rho_{44}^{\rm ind}}{r_{44}}.
\end{equation}
Hence, $\rho_{22}^{\rm ind}$ is the SNR of the dominant harmonic up to which the inaccuracies in the $(4,4)$ harmonic satisfy the indistinguishability criterion.

For each value of $\rho_{22}$, we compute the fraction of NR simulations for which $\rho_{22}\lesssim\rho_{22}^{\rm ind}$, which is shown in the lower panel of
Fig.~\ref{fig:indistinguishability} for standard \texttt{TEOBPM} model, \texttt{SEOBNRv5HM} and the one with the augmented quadratic mode. At $\rho_{22}=20$, the criterion is satisfied by all models for all simulations, while at $\rho_{22}=100$, it is satisfied by $70\%$ of the simulations for the standard \texttt{TEOBPM} model, $98\%$ for \texttt{SEOBNRv5HM} and $96\%$ for our model. Finally, at $\rho_{22}=500$, these fractions decrease to $1\%$, $8\%$ and $59\%$, respectively. Overall, the median threshold $\rho_{22}^{\rm ind}$ increases from approximately 130 for the standard \texttt{TEOBPM} model and 270 for \texttt{SEOBNRv5HM} to 640 for our model.

However, we stress that these numbers should be regarded as indicative, as the mode SNRs do not include the angular factors of the spin-weighted spherical harmonics, so that the ratio $\rho_{44}/\rho_{22}$ of a real source depends on its inclination angle. We leave these investigations for a future work.

\section{Conclusions}
\label{sec:conclusions}

In this work, we extended the \texttt{TEOBPM} post-merger model~\cite{Nagar:2020pcj} of the $(\ell,|m|)=(4,4)$ harmonic by including the quadratic $(2,2,0)\times(2,2,0)$ QNM, activated after the merger through a sigmoid function, with its late-time amplitude and phase fixed by the second-order perturbative calculation of Ref.~\cite{Khera:2024bjs}.

We calibrated these parameters on nonprecessing, quasi-circular SXS simulations and built closed-form fits as function of the progenitor parameters.
Along the equal-mass, equal-spin and non-spinning subsets, the closed-form model has mismatches of order $10^{-4}$, more than one order of magnitude below the standard \texttt{TEOBPM} model.
For generic aligned spins, the geometric mean of the mismatches is approximately $1.3\times10^{-4}$ for the local fits and $4.3\times10^{-4}$ for the closed-form model. The latter is a factor of about 15 below the corresponding mean for the standard \texttt{TEOBPM} model, which is less accurate than the closed-form model in most of the simulations.
With the same mismatch, the $(4,4)$ mode of \texttt{SEOBNRv5HM} has $1.4\times10^{-3}$ over all the simulations, so that our model is more accurate by a factor of about 9 along the two sequences and of 3 for generic spins, while \texttt{SEOBNRv5HM} is more accurate for $\chi_f>0.8$.

For generic spins, the global fits show no evidence of overfitting, as the mismatch of the closed-form model is $4.2\times10^{-4}$ on the calibration and $4.6\times10^{-4}$ on the validation simulations, and the degradation from the local fits to the closed-form model, $\mathcal{M}_{\rm global}/\mathcal{M}_{\rm local}$, is also the same on the two sets. Along the two sequences, the mismatch is $1.3\times10^{-4}$ and $2.2\times10^{-4}$, respectively, and the validation simulations are less accurate where the calibration set leaves gaps, at $\chi=0.6$ and for non-spinning binaries with $1.25<q<2$.
Higher inaccuracy occurs for remnants with $\chi_f>0.8$ and for $1.3<q<2.6$, which contain all the 16 simulations with a mismatch above $10^{-2}$.
In both regions the local fits also degrade, while the numerical error of the simulations has a mean of $1.1\times10^{-5}$ and $5.2\times10^{-6}$, respectively. Around $q\simeq2$, the linear $(4,4,0)$ late-time amplitude is small, and the quadratic mode dominates the signal.

For the events observed so far, the accuracy of the $(4,4)$ mode is not a limiting factor even for the standard \texttt{TEOBPM} model, but, according to the indistinguishability criterion, its error becomes relevant at post-merger SNRs of order 130 in the $(2,2)$ mode, while that of the model presented here becomes relevant at SNRs of order 640, which is the median over the simulations, with the criterion already failing for 4\% of them at $\rho_{22}=100$ (Sec.~\ref{sec:indistinguishability}).

These results show that including information from second-order black hole perturbation theory can substantially improve the EOB modeling of the $(4,4)$ post-merger harmonic, and identify the description of the early nonlinear dynamics, both in the activation of the local ansatz and in its global parametrization, as the main limitation of the present model.
A better description of the activation in the regions where the model is least accurate, a closed-form expression of the quadratic ratio for counter-rotating modes and a denser coverage of those regions with NR simulations are therefore the most natural pathways to further improvements. Waveform systematics in subdominant post-merger harmonics are expected to become important for high-SNR observations with LISA~\cite{Yi:2025pxe,Capuano:2025kkl} and the Einstein Telescope~\cite{Dhani:2024jja,Crescimbeni:2025ytx}, particularly for massive binaries whose merger and ringdown contribute a large fraction of the observed SNR.

This work is part of a broader effort to improve waveform models in view of next-generation detectors, and can be extended in several directions.
We expect this approach to improve the modeling of other modes that receive quadratic contributions~\cite{Giesler:2024hcr,Mitman:2025hgy,Dyer:2025hdt}.
Mode mixing can be included in EOB models with a similar strategy~\cite{Pompili:2023tna}, while the extension to precessing binaries, already partially carried out for late-time models~\cite{Nobili:2025ydt}, is more demanding; in a similar direction, the effect of eccentricity has recently been studied by some of us for the $(2,2)$ harmonic only~\cite{Rao:2026lmz}, but no higher modes were considered.
In all these cases the approach of this work, which adds to the standard EOB model a contribution with a clear physical origin, here the onset of the quadratic mode, can be followed.
In parallel, the model can be used in forecasts for next-generation detectors (see Ref.~\cite{Yi:2024elj} for a similar analysis with a late-time model) to assess the SNR at which a quadratic mode can be confidently detected.
We leave these extensions to future work.

\section*{Acknowledgements}
We thank Luca Maria Del Bono, Andrea Giuseppe Di Francesco, Costantino Pacilio, and Paolo Pani for useful discussions.
We also thank Neev Khera, Jaime Redondo-Yuste and the participants of the Ringdown Inside and Out workshop in Lisbon \cite{RingdownLisbon2026} for fruitful discussions related to this work. F.C.~acknowledges the University of Birmingham for the kind hospitality during the first stages of this project.
This work is partially supported by the MUR FIS2 Advanced Grant ET-NOW (CUP: B53C25001080001), by the INFN TEONGRAV initiative and by the "Ermenegildo Zegna Founder’s Scholarship".
F.C. acknowledges the use of the Claude models of Anthropic (Claude Opus5.5) for support in running the scripts of the analyses, including the configuration file generation of \texttt{bayRing}, the global fit scripts, and editing part of the text.
GC acknowledges support from OpenAI through the Academic Researchers Program and Anthropic through the Scientist Plan, and the use of Opus5.5 and Astra6 to check for inconsistencies and review changes to parts of the text.
Some numerical computations were performed at the Vera cluster supported by MUR and Sapienza University of Rome, and on the Leonardo supercomputer at CINECA.

\clearpage

\onecolumngrid
\appendix

\section{Comparison with QNM fits}
\label{app:qnm_fits}

\begin{figure}[h!]
    \centering
    \includegraphics[width=0.45\linewidth]{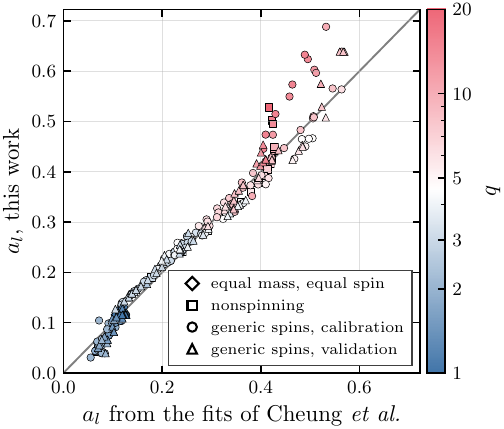}\hfill
    \includegraphics[width=0.45\linewidth]{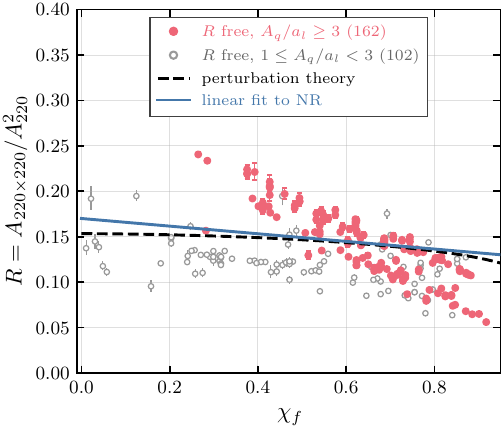}
    \caption{\textbf{Left:} Late-time global fit amplitude $a_{l}$ of the model (see Eq.~\eqref{eq:ainf-generic}), against the amplitude of the $(4,4,0)$ mode of the \texttt{jaxqualin} fits of Ref.~\cite{Cheung:2023vki}, referred to the $(4,4)$ peak, for different mass ratio values, indicated with the colorbar.
    \textbf{Right:} Measurements of the ratio $R$ with 90$\%$ credible level intervals against the remnant spin, in the range of the perturbative calculation of Ref.~\cite{Khera:2024bjs} (dashed). The blue line is the fit to NR of Ref.~\cite{Cheung:2023vki}.}
    \label{fig:qnm-fit-comparison}
\end{figure}

In the left panel of Fig.~\ref{fig:qnm-fit-comparison}, we compare the late-time amplitude of Sec.~\ref{sec:asymptote} with the amplitude of the $(4,4,0)$ mode of the \texttt{jaxqualin} fits of Ref.~\cite{Cheung:2023vki}, where amplitudes and phases are extracted from robust criteria of mode stability.
We compute the ratio $a_{l}/a_{l,\rm jaxqualin}$, whose median value is 1.00. Furthermore, about 75\% of the simulations agree within 10\%, while the main differences are at $1.3<q<2.6$, where the late-time amplitude is small, and at $q>10$, which is outside the range of calibration of \texttt{jaxqualin}. In the latter case, we find that our value of $a_{l}$ is 14\% larger.\\

The late-time amplitude and phase of the quadratic mode are fixed by Eq.~\eqref{eq:quadratic-amplitude} because it cannot be calibrated reliably on the $(4,4)$ mode alone. To test the perturbative value, we repeated the local fits of all the SXS simulations leaving free both the amplitude of the quadratic mode, with a uniform prior $R\in[0.01,0.5]$, and its phase, while the amplitude of the parent mode is still fixed by Eq.~\eqref{eq:A220_modulus}. In the right panel of Fig.~\ref{fig:qnm-fit-comparison}, we show the result of $R(\chi_f)$ against the predictions of perturbation theory of Ref.~\cite{Khera:2024bjs}, and the fit to NR of Ref.~\cite{Cheung:2023vki}.
Where the quadratic mode dominates the signal (i.e., for $A_q/a_{l}\geq3$), the median of $R/R_{\rm PT}$ is 1.00, with a 16--84\% interval of $[0.79,1.20]$. However, $R/R_{\rm PT}$ decreases with the remnant spin: the measured $R$ is above the prediction for all the simulations with $\chi_f<0.5$, by $\simeq30\%$ in median at $0.4\leq\chi_f<0.5$ and by more at lower spins, and below it for all those with $\chi_f>0.8$, by $\simeq15$--$20\%$ in median, crossing it at intermediate spins, where for $0.5\leq\chi_f<0.7$, 91\% of the simulations are within 20\% of the prediction. In contrast, where the two modes are comparable (i.e., for $1\leq A_q/a_{l}<3$), the measured $R$ is underestimated, as it is degenerate with the width of the activation, due to the fact that a larger amplitude that switches on more slowly gives the same waveform in the fitted window. Finally, where the quadratic mode is subdominant, with $A_q/a_{l}<1$, $R$ is poorly constrained.
In summary, a free quadratic mode amplitude would be degenerate with the activation parameters, and this is the reason why it is fixed in the model.

\clearpage

\section{Additional waveform comparisons}
\label{app:reconstructions}

\begin{figure}[H]
    \centering
    \includegraphics[width=0.88\linewidth]{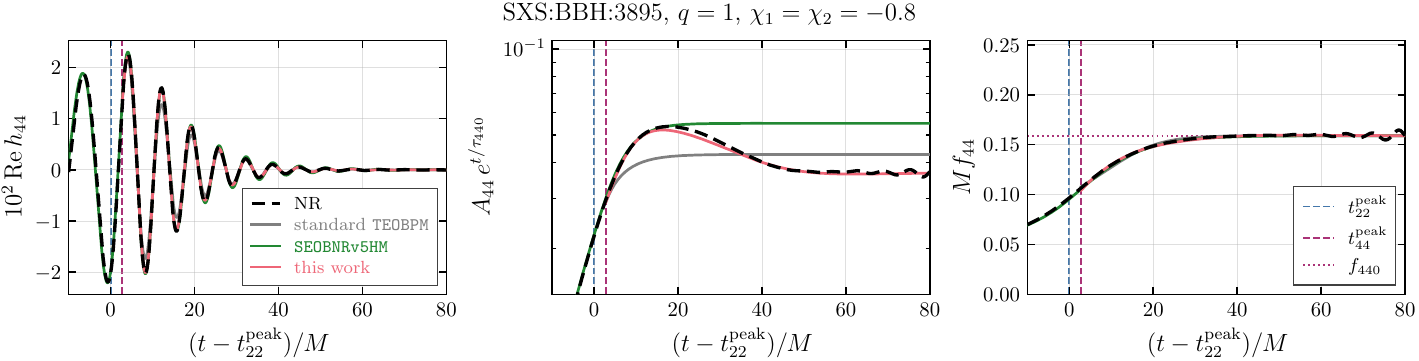}
    \includegraphics[width=0.88\linewidth]{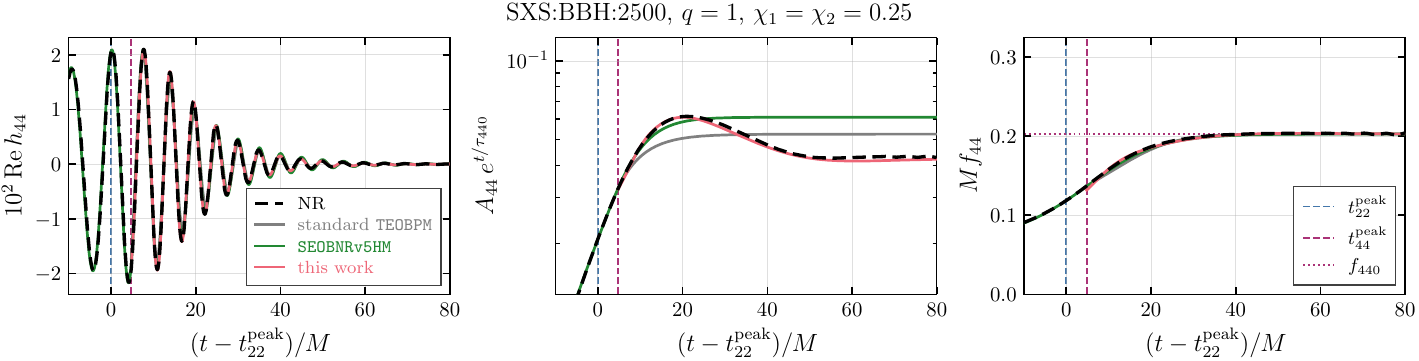}
    \includegraphics[width=0.88\linewidth]{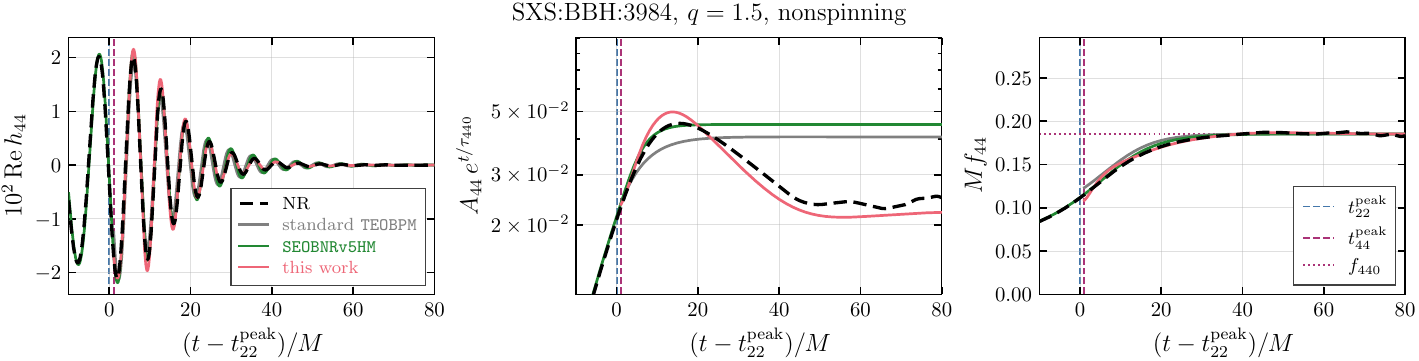}
    \includegraphics[width=0.88\linewidth]{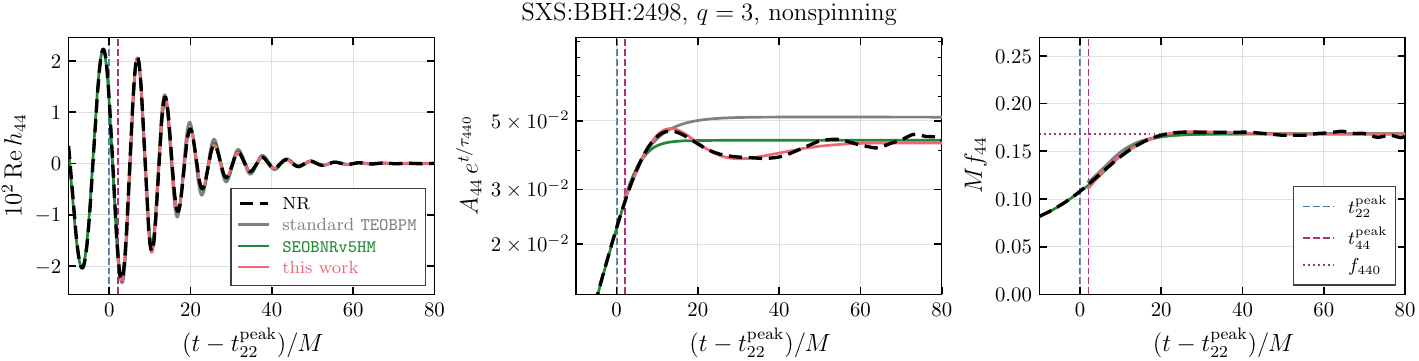}
    \caption{Same as Fig.~\ref{fig:reconstruction} for four additional simulations. The mismatches $(\mathcal{M}_{\rm TEOBPM}, \mathcal{M}_{\rm SEOBNRv5HM}, \mathcal{M}_{\rm global})$ refer to the standard \texttt{TEOBPM}, \texttt{SEOBNRv5HM}, and our model, respectively. From top to bottom: SXS:BBH:3895 ($q=1$, $\chi_1=\chi_2=-0.8$), with mismatches $(3.4\times10^{-3},\,5.7\times10^{-4},\,$$8.8\times10^{-5}$$)$; SXS:BBH:2500 ($q=1$, $\chi_1=\chi_2=0.25$), with $(1.2\times10^{-2},\,2.6\times10^{-3},\,$$3.0\times10^{-4}$$)$; SXS:BBH:3984 ($q=1.5$, non-spinning), with $(3.6\times10^{-2},\,4.6\times10^{-3},\,$$5.6\times10^{-3}$$)$; SXS:BBH:2498 ($q=3$, non-spinning), with $(6.9\times10^{-3},\,1.2\times10^{-3},\,$$1.2\times10^{-4}$$)$.}
    \label{fig:reconstruction-app-1}
\end{figure}

\begin{figure}[tb]
    \centering
    \includegraphics[width=\linewidth]{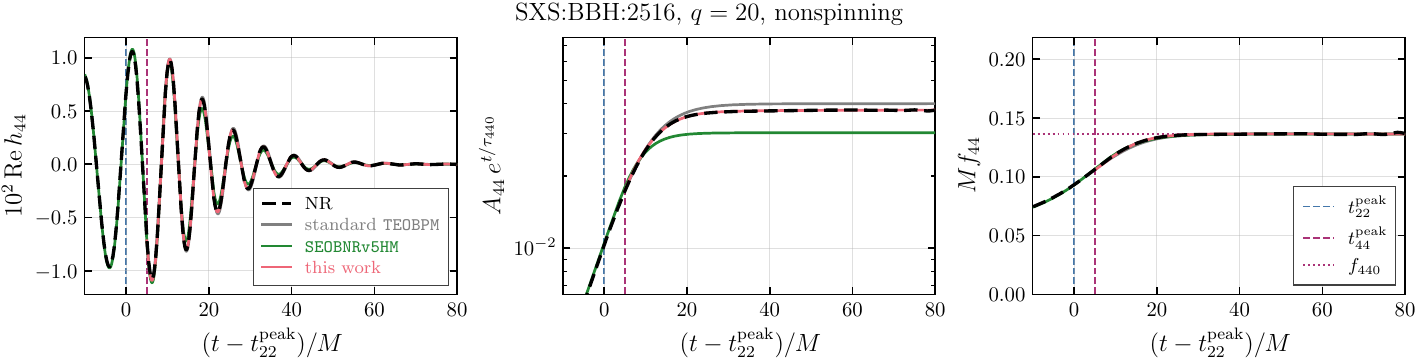}
    \includegraphics[width=\linewidth]{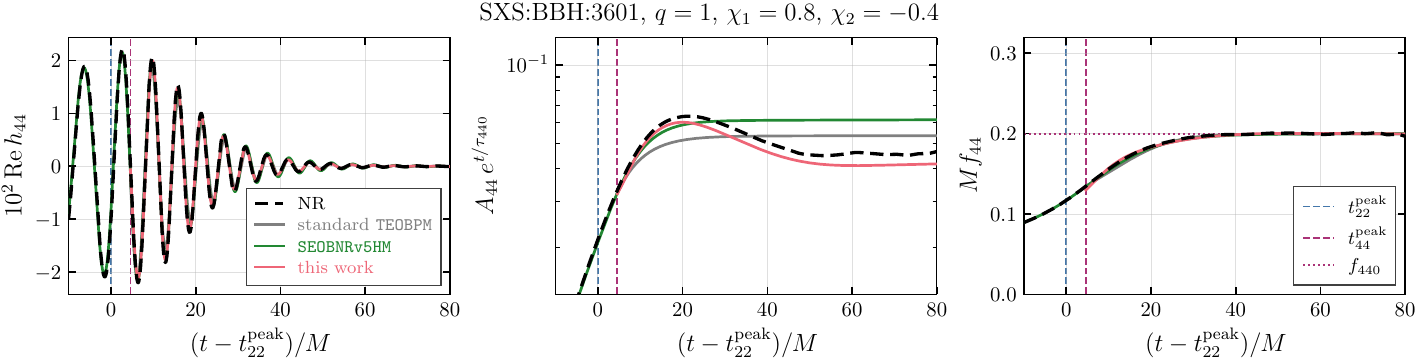}
    \includegraphics[width=\linewidth]{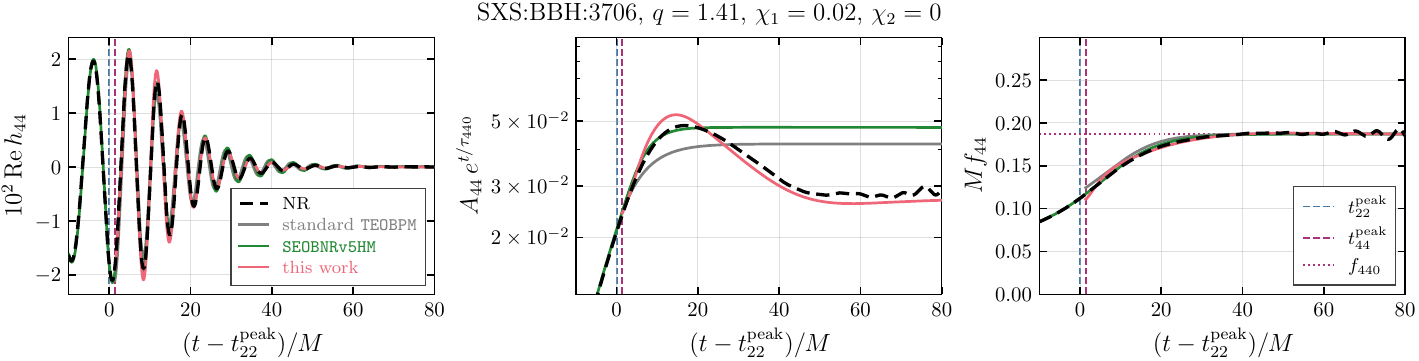}
    \includegraphics[width=\linewidth]{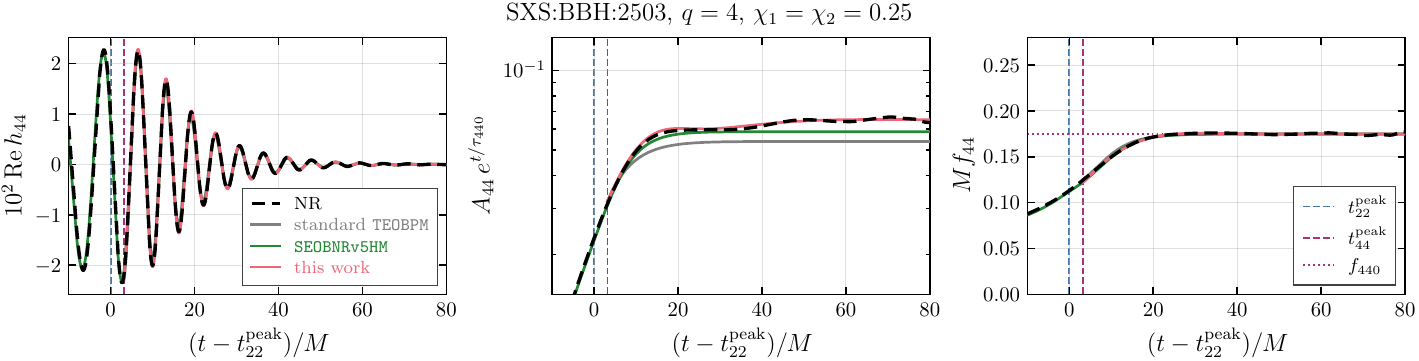}
    \caption{Same as Fig.~\ref{fig:reconstruction-app-1}, with the same convention for the mismatches $(\mathcal{M}_{\rm TEOBPM}, \mathcal{M}_{\rm SEOBNRv5HM},  \mathcal{M}_{\rm global})$. From top to bottom: SXS:BBH:2516 ($q=20$, non-spinning), with mismatches $(8.9\times10^{-4},\,2.7\times10^{-3},\,$$3.4\times10^{-5}$$)$; SXS:BBH:3601 ($q=1$, $\chi_1=0.8$, $\chi_2=-0.4$), with $(9.8\times10^{-3},\,2.4\times10^{-3},\,$$3.7\times10^{-4}$$)$; SXS:BBH:3706 ($q=1.41$, $\chi_1=0.02$, $\chi_2=0$), with $(2.5\times10^{-2},\,2.1\times10^{-3},\,$$4.0\times10^{-3}$$)$; SXS:BBH:2503 ($q=4$, $\chi_1=\chi_2=0.25$), with $(3.3\times10^{-3},\,1.9\times10^{-4},\,$$3.2\times10^{-5}$$)$.}
    \label{fig:reconstruction-app-2}
\end{figure}

Figs.~\ref{fig:reconstruction-app-1}--\ref{fig:reconstruction-app-2} extend Fig.~\ref{fig:reconstruction} to additional simulations of the three sets, chosen to cover the mass ratios and spins of the catalogue. The mismatches of the standard \texttt{TEOBPM} model, of \texttt{SEOBNRv5HM} and of the closed-form model are given in the captions, in this order.

\clearpage

\twocolumngrid

\bibliography{References}

\end{document}